\documentclass[aps,prx,reprint,amsmath,amssymb,nofootinbib,superscriptaddress,longbibliography]{revtex4-1}
\usepackage{array}[=2016-10-06]

\usepackage[dvipsnames]{xcolor}  
\usepackage[colorlinks]{hyperref}
\usepackage{times}
\usepackage{graphicx}
\usepackage{dcolumn}
\usepackage{bm}
\usepackage{amsmath}
\usepackage{amsfonts}
\usepackage{indentfirst}
\usepackage{float}
\usepackage{subfigure}
\usepackage{algorithm}
\usepackage{algorithmicx}
\usepackage{algpseudocode}
\usepackage{verbatim}
\usepackage{makecell}
\usepackage{braket}
\usepackage{multirow}

\usepackage{booktabs}
\usepackage{tikz}
\usetikzlibrary{arrows.meta,positioning}

\newcommand{\HFRC}[1][Hefei National Research Center for Physical Sciences at the Microscale and School of Physical Sciences, University of Science and Technology of China, Hefei 230026, China]{\affiliation{#1}}
\newcommand{\SHRC}[1][Shanghai Research Center for Quantum Science and CAS Center for Excellence in Quantum Information and Quantum Physics, University of Science and Technology of China, Shanghai 201315, China]{\affiliation{#1}}
\newcommand{\HFNL}[1][Hefei National Laboratory, University of Science and Technology of China, Hefei 230088, China]{\affiliation{#1}}

\begin{document}

\title{\textbf{Comp-BP: a high-accuracy belief propagation decoder for real-time decoding of quantum stabilizer codes}} 

\author{Zhengzhong Yi}
\thanks{These authors contributed equally to this work.}
\HFRC
\SHRC
\HFNL

\author{Shijia Zhang}
\thanks{These authors contributed equally to this work.}
\HFRC
\SHRC
\HFNL

\author{Le Niu}
\thanks{These authors contributed equally to this work.}
\SHRC
\HFNL

\author{Xinpeng Yang}%
\HFRC
\SHRC
\HFNL

\author{Fusheng Chen}
\email{cfskaka@ustc.edu.cn}
\HFRC
\SHRC
\HFNL

\date{\today}

\begin{abstract}
We propose an improved belief propagation decoder named Competitive-BP (Comp-BP). Using an ensemble of independent EWAInit-BP, Comp-BP exhibits high decoding accuracy and strong potential for parallel hardware implementation. With sufficient parallel hardware and a fixed per-instance iteration budget, Comp-BP can substantially improve decoding accuracy by increasing the ensemble size while keeping the iteration-stage latency nearly constant. Compared to IBM's Relay-BP-5, Comp-BP achieves substantially lower logical error rates across the tested surface, color, gross, and two-gross codes. Estimates under a fully parallel timing model also indicate lower decoding latency and substantially smaller shot-to-shot fluctuations. On the Zuchongzhi~3.2 logical-operation dataset, Comp-BP also provides a modest but consistent improvement over Tesseract, supporting its potential for high-accuracy decoding of logical operations. These benchmark results support a shift in the principal design trade-off in real-time quantum decoding: from trading time for accuracy to trading hardware for accuracy.
\end{abstract}

\maketitle

\section{Introduction}
Quantum error correction (QEC) is a cornerstone of efforts to realize large-scale, universal fault-tolerant quantum computing\cite{terhal2015quantum}. Implementing QEC on physical hardware requires classical decoders that combine high decoding accuracy with sufficient throughput\cite{google2025belowthreshold}. Among the available decoding approaches, belief propagation (BP) is a promising candidate for real-time error correction because of three key advantages:

First, BP is inherently parallelizable. Under a parallel (or flooding) schedule, all check-node messages are updated in parallel, followed by parallel updates of all variable-node messages\cite{kschischang2001factor}. For code families with bounded Tanner-graph node degrees, the parallel time complexity per iteration is $O(1)$ under an idealized model with sufficient parallel hardware resources. Consequently, with a fixed maximum number of iterations, the overall parallel time complexity is also $O(1)$.

Second, BP with parallel scheduling is well suited to hardware acceleration. Unlike some matching-based decoders, which involve dynamic and irregular data structures\cite{higgott2025sparse}, BP uses a fixed message-passing graph and a regular update schedule. These features facilitate deep pipelining and extensive parallelization in FPGA or ASIC implementations\cite{maurer2025real}.

Third, BP offers broad applicability. In principle, BP can be formulated for any stabilizer code using an appropriate parity-check representation\cite{kuo2020refined}. Although its decoding performance varies across code families, this flexibility makes it a valuable framework for exploring emerging quantum codes, particularly quantum low-density parity-check (QLDPC) codes\cite{breuckmann2021quantum}.

However, standard BP often suffers from low decoding accuracy when applied to quantum codes, such as surface code and other QLDPC codes. This is primarily due to short cycles and high degeneracy inherent in quantum code structures, which lead to oscillations and symmetry traps\cite{poulin2008iterative,raveendran2021trapping}. To enhance decoding performance, hybrid schemes integrating BP with post-processing algorithms --- such as ordered statistics decoding (OSD)\cite{panteleev2021degenerate}, local statistics decoding (LSD)\cite{hillmann2025localized}, and minimum weight perfect matching (MWPM)\cite{PhysRevX.13.031007} --- have been extensively explored. Among these, BP-OSD achieves significant accuracy gains but suffers from high computational complexity ($O(N^3)$), making hardware-level parallel acceleration extremely challenging. While BP-LSD reduces complexity and enables partial parallelism through cluster-based processing, its accuracy is generally lower than that of BP-OSD. BP-MWPM offers near-linear complexity and excels on surface code; however, its applicability to general QLDPC codes is limited by the lack of hypergraph matching support. Furthermore, the dynamic and irregular data structures of MWPM hinder efficient hardware parallelization. Crucially, the $O(1)$ parallel-time scaling of fixed-budget BP does not generally extend to the full decoder once these post-processing stages are included. 

To reduce the reliance on post-processing, Chen et al.\cite{chen2025improved} proposed EWAInit-BP, which significantly improves accuracy by introducing memory factors during iterations without external assistance. Building upon EWAInit-BP (referred to as Mem-BP), Müller et al.\cite{muller2025improved} recently proposed Relay-BP. By extending the memory factors to negative values, they proposed Disordered Memory BP (DMem-BP) and utilized an ensemble decoding strategy to serially `relay' multiple DMem-BP instances. Relay-BP outperforms BP-OSD on gross codes ($d=12$) and two-gross codes ($d=18$); notably, on surface codes, its decoding accuracy approaches or even exceeds that of MWPM. Moreover, this architecture is amenable to hardware acceleration, as demonstrated by Maurer \textit{et al.}, who implemented real-time decoding for gross codes on FPGAs\cite{maurer2025real}.

Nevertheless, Relay-BP still leaves room for improvement. While individual DMem-BP instances are fully parallelizable, the ``relay'' mechanism between different instances remains inherently serial. This leads to several concerns: (1) for codes with large distances, the excessive number of relay stages may incur substantial cumulative latency; (2) to reach a specified number of solutions ($S$), the maximum number of relay legs ($R$) must often be set to hundreds, with each leg iterating dozens of times. This creates significant latency jitter—the discrepancy between best-case and worst-case total iterations is vast. Even if the average latency meets real-time requirements, the worst-case scenario might exceed the operational threshold, posing a reliability risk to the stable execution of fault-tolerant quantum computing systems.

To overcome the serial bottleneck inherent in the Relay-BP mechanism, we propose Competitive-BP (Comp-BP), a parallel ensemble-based BP decoder. Comp-BP comprises multiple independent EWAInit-BP instances, instead of DMem-BP instances used in Relay-BP, to perform competitive parallel decoding, employing a scoring strategy to evaluate the results of the instances. Each EWAInit-BP instance incorporates a monitor--switch mechanism: if it fails to converge within a prescribed number of iterations, it switches to a new set of memory factors, while retaining its accumulated beliefs and edge messages. These sets of memory factors can be generated before decoding and loaded into the instance as needed. The monitor--switch mechanism can effectively improve decoding accuracy. For a given target logical error rate (LER), it can reduce the number of EWAInit-BP instances required by Comp-BP, thereby lowering the classical computational resource requirements.

It should be noted that DMem-BP generalizes EWAInit-BP by allowing memory factors to take both positive and negative values. In Relay-BP, negative memory factors can help successive relay legs escape from trapping sets and previously found syndrome-consistent solutions to explore alternative candidates. In Comp-BP, each instance starts from the original priors without inheriting posterior information from other instances. Within each instance, the monitor--switch mechanism is intended to increase the convergence probability, while independent parallel decoding provides candidate diversity. These design differences motivate our use of positive memory factors, a choice supported by the memory-factor heatmaps and Bayesian optimization results presented in Sec.~\ref{sec:benchmarks} for the configurations studied. Accordingly, Comp-BP uses EWAInit-BP rather than DMem-BP. For practical implementations, this restriction narrows the search space for optimizing the memory-factor sampling intervals and simplifies parameter tuning.

Inspired by the Libra decoder\cite{jones2024improved}, Comp-BP operates in two distinct modes: BEST mode and DEGEN mode. In BEST mode, the decoder selects the result with the highest individual score as the final output. In DEGEN mode, results are aggregated according to their respective logical equivalence classes, and the class with the largest summed probability is chosen as the final output. Comp-BP enhances decoding accuracy by scaling the number of parallel EWAInit-BP instances. Unlike Relay-BP, which relies on increasing the number of serial relay legs ($R$) and sought solutions ($S$), Comp-BP can execute all instances concurrently. Consequently, with sufficient parallel hardware and a fixed maximum iteration budget, increasing the ensemble size does not increase the maximum BP iteration depth, thereby keeping the BP-stage latency nearly constant. The additional latency associated with candidate scoring and selection is estimated in Sec.~\ref{sec:estimation_latency}. Under the fully parallel timing model considered in Sec.~\ref{sec:estimation_latency}, Comp-BP exhibits substantially smaller estimated shot-to-shot latency fluctuations than Relay-BP-5 in the tested configurations.

Parallel BP ensembles have also been explored using code automorphisms \cite{koutsioumpas2025automorphism} and multiple parity-check representations \cite{rabeti2026multiple}. BP-SF employs independent syndrome-flipping trials as a parallel post-processing stage after an initial BP attempt fails \cite{wang2026fully}, and its GPU extension incorporates posterior-initialized disordered-memory retries \cite{wang2026gpu}. In contrast, Comp-BP runs independent EWAInit-BP instances in parallel on the same Tanner graph and measured syndrome, using independently sampled memory factors to explore different decoding trajectories. Each instance is initialized directly from the original priors, without depending on a preliminary BP attempt. 

Simulation benchmarks across surface, color, gross, and two-gross codes show that Comp-BP achieves lower logical error rates than Relay-BP-5 in the tested configurations. On the Zuchongzhi~3.2 logical-operation dataset\cite{lin2026surfaceoperations}, Comp-BP in DEGEN mode also provides a modest but consistent improvement over Tesseract\cite{grbic2026accelerating}.

Comp-BP reframes the principal design trade-off in real-time quantum decoding: from trading time for accuracy to trading hardware for accuracy. A common route to higher decoding accuracy is to extend sequential computation, whether through additional iterations, serial ensemble stages, or auxiliary decoding procedures such as OSD or matching-based postprocessing. Such improvements can consume an increasing fraction of the available real-time budget. Comp-BP instead expands the search over candidate solutions through computational width: with sufficient parallel hardware and a fixed per-instance iteration budget, a larger ensemble of independent BP instances can explore more decoding trajectories concurrently. This parallelism within a single decoding problem differs from parallel window decoding, which distributes portions of the syndrome history across processors to increase throughput \cite{skoric2023parallel,tan2023scalable}.  Although candidate scoring, global decision logic, and communication and routing delays still contribute to end-to-end latency, the ensemble no longer incurs the cumulative BP execution time of a serial relay. Realizing hundreds to thousands of fully concurrent BP instances motivates dedicated ASIC architectures, whose area, power consumption, routing requirements, and design and fabrication costs must be weighed against the desired decoding accuracy under a prescribed latency budget.

The remainder of this paper is structured as follows. In Sec.~\ref{sect_comp_bp}, we describe the parallel architecture of the Comp-BP decoder in detail. Sec.~\ref{sec:benchmarks} describes the selection of memory-factor sampling intervals and iteration budgets, evaluates the effects of the monitor--switch mechanism, decoding mode, and ensemble size on decoding accuracy, and compares Comp-BP with other decoders using simulated and experimental datasets. Sec.~\ref{sec:estimation_latency} presents our estimates of the decoding latency of Comp-BP. Finally, we conclude the paper in Sec.~\ref{sec:conclusion}.

\section{Comp-BP}
\label{sect_comp_bp}

\subsection{Architecture}
\label{architecture}
\begin{figure*}[!t]
    \centering
    \includegraphics[width=1\linewidth]{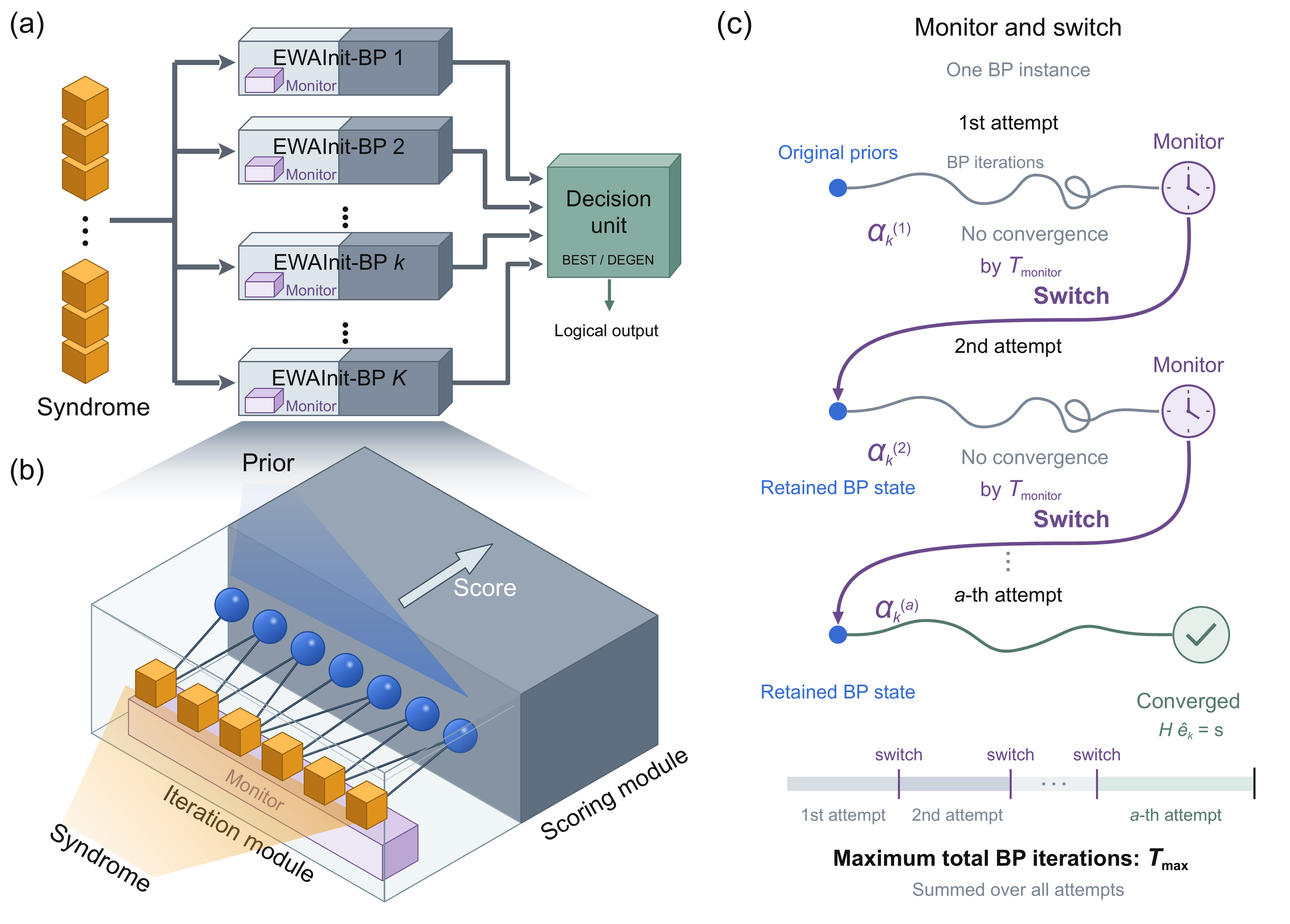}
    \caption{Architecture of Comp-BP and its monitor--switch mechanism. (a) Syndrome distribution, parallel EWAInit-BP decoding, and final candidate selection. (b) Internal structure of an EWAInit-BP instance, showing the iteration module, scoring module, and monitor within the iteration module. Blue spheres and yellow cubes represent variable nodes and check nodes, respectively. (c) Successive decoding attempts within one instance. The monitor-triggered switch uses a new set of memory factors, and the total number of BP iterations across all attempts is bounded by $T_{\max}$.}
    \label{fig_architecture}
\end{figure*}

Fig.~\ref{fig_architecture} (a) illustrates the overall architecture of Comp-BP, which comprises a syndrome distribution network, an array of $K$ parallel EWAInit-BP instances, and a decision unit (DU). Here, $K$ is the ensemble size. The measured syndrome vector $\bm{s}$ is broadcast to all instances, each of which uses independently generated memory factors to promote diversity among the decoding trajectories. Each instance contains an iteration module (IM) and a scoring module (SM), with a monitor embedded within the IM. Starting from the original priors, the IM performs BP iterations on the Tanner graph using the measured syndrome $\bm{s}$ and forms a hard-decision estimate $\hat{\bm{e}}_k$ from the posterior information. The monitor checks for convergence by testing whether $H\hat{\bm{e}}_k = \bm{s}$. When the IM stops iterating, the SM scores the final hard-decision estimate. If an attempt remains unconverged after $T_{\mathrm{monitor}}$ iterations and the total iteration budget is not exhausted, the monitor triggers the switch shown in Fig.~\ref{fig_architecture} (c) by loading a new set of memory factors for the next attempt while retaining the accumulated beliefs and edge messages. The switches do not reset the cumulative iteration count, which is capped at $T_{\max}$ for each instance. Each instance reports its final candidate estimate $\hat{\bm{e}}_k$, score, convergence flag $f_k$, and logical-class label $\mathcal{L}_k$ to the DU. The DU aggregates these outputs and performs a global selection among the converged candidate solutions to produce the final decoding result.

Unlike Relay-BP\cite{muller2025improved}, the $K$ EWAInit-BP instances in Comp-BP do not exchange posterior information or decoding states with one another, as illustrated in Fig.~\ref{fig_architecture}. In Relay-BP, successive legs utilize the posterior information from the previous leg to initialize their iterations. The reason is that even if a preceding leg fails to converge, its posterior information might still contain valuable clues about the underlying error pattern. Indeed, Müller \textit{et al.} observed that relay ensembling ``improves both convergence rate and solution quality'' compared to independent ensembling \cite{muller2025improved}.

However, this relay mechanism poses two potential risks in high-accuracy, real-time decoding scenarios. First, although relaying posterior information can accelerate convergence in subsequent legs, the sequential execution of multiple legs may still require a large total number of iterations. Although Relay-BP has been reported to achieve low average iteration counts, fixing $R$ and $S$ does not guarantee a similarly small worst-case total: difficult syndromes may require exhausting the allowed relay legs and their per-leg iteration budgets. Second, if the posterior information from an early stage deviates significantly from the true error pattern, this negative bias may mislead subsequent legs into incorrect dynamical evolution trajectories. This makes it difficult for the subsequent legs to go back to the correct local convergence region through their own memory factors.

In contrast, Comp-BP adopts a ``space-for-time'' strategy by executing $K$ EWAInit-BP instances in parallel. Each instance is assigned a cumulative budget of $T_{\max}$ BP iterations across all switch attempts, thereby bounding the iteration depth of the parallel BP stage by $T_{\max}$. The instances do not exchange posterior information, which prevents posterior biases arising in one instance from propagating to the others. Independently generated memory factors promote diversity among the decoding trajectories and the resulting candidate solutions.

\subsection{Tanner graph construction from the detector error model}
\label{sec:tanner_graph}

We construct the Tanner graph from a detector error model (DEM) \cite{gidney2021stim}, which describes independent error mechanisms and their effects on detectors and logical observables. Error mechanisms that flip identical sets of detectors and logical observables correspond to variable nodes with identical check-node neighborhoods. When two such variable nodes share at least two check nodes, they form four-cycles that can introduce correlations between BP messages and impair decoding performance. We therefore merge such mechanisms into a single effective mechanism before graph construction to eliminate these four-cycles. Related merging of degenerate error locations has also been studied for circuit-level BP decoding \cite{kuo2026streaming}.

Let $\mathcal{G}_n$ denote a group of such mechanisms, and let
$q_i$ be the occurrence probability of original mechanism $i$.
The merged mechanism represents the parity of the error
occurrences within $\mathcal{G}_n$, with occurrence probability
\begin{equation}
    p_n
    =
    \frac{1-\prod_{i\in\mathcal{G}_n}(1-2q_i)}{2}.
\end{equation}
The merged mechanisms remain independent because the groups are disjoint. Since all mechanisms within a group have identical detector and logical-observable effects, this merging preserves the joint distribution of detector and logical-observable flips.

For the resulting DEM with $N$ error mechanisms and $M$ detectors, we construct a Tanner graph with one variable node (VN) per error mechanism and one check node (CN) per detector. Variable node $n$ is connected to check node $m$ if mechanism $n$ flips detector $m$. The corresponding binary matrix $H\in\mathrm{GF}(2)^{M\times N}$ has $H_{mn}=1$ precisely when this connection exists, giving the decoding constraint
\begin{equation}
    H\bm{e}=\bm{s}
    \quad \text{over } \mathrm{GF}(2),
\end{equation}
where $e_n$ indicates whether merged mechanism $n$ occurs, and $\bm{s}$ is the measured syndrome vector. The logical-observable labels of each mechanism are retained to determine the logical effect of a candidate solution. Let $Q$ denote the number of tracked logical observables, and let $O\in\mathrm{GF}(2)^{Q\times N}$ be the logical-observable matrix, where $O_{jn}=1$ if error mechanism $n$ flips logical observable $j$. For a candidate estimate $\hat{\bm{e}}_k$, we define its logical-observable label as
\begin{equation}
    \label{eq:logical_observable_label}
    \mathcal{L}_k = O\hat{\bm{e}}_k
    \quad \text{over } \mathrm{GF}(2).
\end{equation}
For a fixed measured syndrome, syndrome-consistent candidates with the same label belong to the same logical equivalence class with respect to the tracked observables. Throughout this work, $\mathcal{L}$ denotes the label identifying such a class. The label is also well defined for an unconverged estimate, in which case it represents only a tentative logical-observable prediction. Using the full detector matrix $H$ and syndrome $\bm{s}$ in a single Tanner graph corresponds to the \textbf{\emph{XYZ-decoding}} formulation of Relay-BP~\cite{muller2025improved}. 

Both IM and SM use this merged DEM. In the following subsections, $N$, $p_n$, and $\bm{e}$ refer to the merged representation, and the original priors refer to the fixed probabilities $\{p_n\}$ before BP updates.

\subsection{Iteration module}
\label{sec:iteration_module}

The IM of instance $k$ performs min-sum BP updates on the Tanner graph and produces a hard-decision estimate $\hat{\bm{e}}_k$. It uses a flooding schedule, which allows all node updates within each stage to be performed in parallel. We call a sequence of iterations using a fixed set of memory factors an \emph{attempt}. We index each iteration by $(a,u)$, where $a$ is the attempt index and $u$ is the local iteration index within that attempt, starting at $u=1$. The cumulative iteration count $t_k$ starts at zero and is bounded by $T_{\max}$ across all attempts of instance $k$.

For variable node $n$ of the Tanner graph defined in
Sec.~\ref{sec:tanner_graph}, the original prior log-likelihood
ratio (LLR) is
\begin{equation}
    \lambda_n = \ln\frac{1-p_n}{p_n}.
\end{equation}
The original prior LLRs $\{\lambda_n\}$ and the measured syndrome
$\bm{s}$ remain fixed throughout decoding. At the start of the
first attempt ($a=1$), instance $k$ initializes its
variable-to-check messages and effective prior LLRs as
\begin{equation}
    \label{eq:im_initial_state}
    L_{k,n\to m}^{(1,0)} = \lambda_n,
    \qquad
    \Lambda_{k,n}^{(1,1)} = \lambda_n.
\end{equation}
Here, $L_{k,n\to m}^{(1,0)}$ is the message available to check
node $m$ before the first iteration, and $\Lambda_{k,n}^{(1,1)}$
is the effective prior used by variable node $n$ in that
iteration. We denote the memory factor of variable node $n$ in
attempt $a$ of instance $k$ by $\alpha_{k,n}^{(a)}$.
Each BP iteration consists of the following three stages.

\textbf{1. Check-to-variable messages.}
Check node $m$ computes its message to variable node $n$ from
the incoming messages on its other edges,
\begin{equation}
\begin{split}
    L_{k,m\to n}^{(a,u)}
    &= (-1)^{s_m}
    \prod_{n'\in\mathcal{N}(m)\setminus\{n\}}
    \operatorname{sgn}\!\left(L_{k,n'\to m}^{(a,u-1)}\right)
    \\
    &\quad {}\times
    \min_{n'\in\mathcal{N}(m)\setminus\{n\}}
    \left|L_{k,n'\to m}^{(a,u-1)}\right|,
\end{split}
\end{equation}
where $\mathcal{N}(m)$ is the set of variable nodes adjacent to
check node $m$, and $s_m$ is the corresponding measured syndrome
bit.

\textbf{2. Posterior LLR, hard decision, and memory update.}
Variable node $n$ combines its current effective prior with the
incoming check-to-variable messages to obtain the posterior LLR
\begin{equation}
    L_{k,n}^{\mathrm{post},(a,u)}
    =
    \Lambda_{k,n}^{(a,u)}
    +
    \sum_{m\in\mathcal{N}(n)} L_{k,m\to n}^{(a,u)},
\end{equation}
where $\mathcal{N}(n)$ is the set of check nodes adjacent to
variable node $n$. The corresponding hard decision is
\begin{equation}
    \hat{e}_{k,n}^{(a,u)}
    =
    \begin{cases}
        1, & L_{k,n}^{\mathrm{post},(a,u)} < 0,\\
        0, & L_{k,n}^{\mathrm{post},(a,u)} \geq 0.
    \end{cases}
\end{equation}
The node then updates its effective prior for the next iteration,
\begin{equation}
    \label{eq:im_memory_update}
    \Lambda_{k,n}^{(a,u+1)}
    =
    \alpha_{k,n}^{(a)} L_{k,n}^{\mathrm{post},(a,u)}
    +
    \left(1-\alpha_{k,n}^{(a)}\right)\lambda_n.
\end{equation}
In this convention, $\alpha_{k,n}^{(a)}$ weights the posterior
LLR, and $1-\alpha_{k,n}^{(a)}$ weights the original prior LLR.
Ref.~\cite{chen2025improved} uses the coefficient of the original
prior as the memory parameter. EWAInit-BP uses positive memory
factors. DMem-BP also permits negative factors, which can help
break symmetries and escape trapping
sets~\cite{muller2025improved}.

\textbf{3. Variable-to-check messages.}
Using the updated effective prior, variable node $n$ computes its
outgoing message to check node $m$ as
\begin{equation}
    \label{eq:im_vn_to_cn}
    L_{k,n\to m}^{(a,u)}
    =
    \Lambda_{k,n}^{(a,u+1)}
    +
    \sum_{m'\in\mathcal{N}(n)\setminus\{m\}}
    L_{k,m'\to n}^{(a,u)}.
\end{equation}
Check node $m$ uses this message at the start of the next
iteration.

\textbf{Monitor--switch mechanism.}
After each iteration, the IM increments $t_k$ and checks whether
the current hard decision satisfies the measured syndrome. It sets
the convergence flag $f_k^{(a,u)}$ to one if
$H\hat{\bm{e}}_k^{(a,u)}=\bm{s}$ and to zero otherwise.
If $f_k^{(a,u)}=0$, $u\geq T_{\mathrm{monitor}}$, and
$t_k<T_{\max}$, the monitor loads the next independently
generated set of memory factors, $\{\alpha_{k,n}^{(a+1)}\}$,
and starts attempt $a+1$.

Let $U$ denote the final local iteration of attempt $a$ at such
a switch. The starting state of attempt $a+1$ is
\begin{equation}
    \label{eq:im_switch_state}
    \begin{aligned}
        L_{k,n\to m}^{(a+1,0)}
            &= L_{k,n\to m}^{(a,U)},\\
        \Lambda_{k,n}^{(a+1,1)}
            &= \Lambda_{k,n}^{(a,U+1)}.
    \end{aligned}
\end{equation}
Both quantities on the right-hand side of
Eq.~\eqref{eq:im_switch_state} have already been computed by
the end of iteration $U$. The outgoing message is the one
formed in Eq.~\eqref{eq:im_vn_to_cn}, and the effective prior
is the one prepared for the next iteration in
Eq.~\eqref{eq:im_memory_update}. The cumulative count $t_k$
is carried forward.

In the first iteration of attempt $a+1$, the check-node update
uses the inherited variable-to-check messages, and the posterior
calculation uses the inherited effective prior. The new factor
$\alpha_{k,n}^{(a+1)}$ first enters the memory update in
Eq.~\eqref{eq:im_memory_update}, which computes
$\Lambda_{k,n}^{(a+1,2)}$. The variable-to-check messages
formed in that same iteration use this updated prior.

The relay mechanism in Relay-BP is intended to help the decoder escape from trapping sets and previously found syndrome-consistent solutions in search of alternative candidates. In contrast, Comp-BP introduces the monitor--switch mechanism to increase the convergence probability of each EWAInit-BP instance. For a fixed ensemble size $K$, if the probability that a converged candidate belongs to the correct logical equivalence class remains unchanged, increasing the convergence probability increases the expected number of candidates in that class, which can help improve the decoding accuracy of Comp-BP. This rationale has been supported by Table~\ref{tab:monitor_switch_convergence} and Fig.~\ref{fig:accuracy_vs_ensemble_size} in   Sec.~\ref{sec:monitor_switch_ensemble_size_decoding_mode}.

\textbf{Early-break:}
The IM stops iterating upon finding its first syndrome-consistent hard-decision estimate or when its cumulative iteration count across all attempts reaches $T_{\max}$. The hard-decision estimate and convergence flag are then forwarded to the SM.

The DU waits until all $K$ instances have completed scoring and their outputs are available before performing global selection. Early-break can reduce the executed iterations, although the parallel BP stage still reaches its maximum iteration depth if any instance exhausts its budget. The worst-case BP iteration depth therefore remains bounded by $T_{\max}$.
\subsection{Scoring module}
\label{sec:scoring_module}

The SM evaluates the final hard-decision estimate $\hat{\bm{e}}_k$ produced by the IM. Scoring begins after the IM stops iterating, either upon finding a syndrome-consistent estimate or upon exhausting its cumulative iteration budget. The same scoring rules apply under both termination conditions and are independent of the switch history. The convergence flag $f_k$ and the corresponding logical equivalence label $\mathcal{L}_k$ accompany the score, allowing the DU to identify and utilize the syndrome-consistent candidate solutions.

All candidate solutions are evaluated using the original priors. Although the memory factors $\alpha_{k,n}^{(a)}$ promote diversity during candidate generation, the resulting message-passing beliefs do not directly provide the joint probability of a complete error pattern as computed from the original priors. Evaluating candidate solutions with the original priors therefore provides a common probabilistic reference across instances and attempts. This principle is consistent with the original-prior-based solution weighting in Relay-BP \cite{muller2025improved}. A similar separation between candidate generation and evaluation appears in Libra, which evaluates candidate assignments using unperturbed weights \cite{jones2024improved}. 

For the merged DEM defined in Sec.~\ref{sec:tanner_graph},
the probability assigned to a candidate solution
$\hat{\bm{e}}_k$ is
\begin{equation}
    P_{\mathrm{DEM}}(\hat{\bm{e}}_k)
    =
    \prod_{n=1}^{N}
    p_n^{\hat{e}_{k,n}}
    (1-p_n)^{1-\hat{e}_{k,n}}.
\end{equation}
Using the original prior LLRs
$\lambda_n=\ln((1-p_n)/p_n)$ defined in
Sec.~\ref{sec:iteration_module}, its log-probability becomes
\begin{equation}
    \ln P_{\mathrm{DEM}}(\hat{\bm{e}}_k)
    =
    C-W_k,
\end{equation}
where
\begin{equation}
    C=\sum_{n=1}^{N}\ln(1-p_n),
    \qquad
    W_k=\sum_{n=1}^{N}\hat{e}_{k,n}\lambda_n.
\end{equation}
$W_k$ is the weight of the candidate solution $\hat{\bm{e}}_k$. Since $C$ is common to all candidates for a given DEM, a lower weight corresponds to a higher candidate probability. The SM uses $W_k$ to compute a normalized score for the BEST mode and a reduced log-likelihood for the DEGEN mode.

For the \textbf{BEST mode}, the SM provides an $L_1$-normalized score:
\begin{equation}
\begin{split}
    \mathcal{S}(\hat{\bm{e}}_k)
    &=
    \frac{
        \sum_{n=1}^{N}
        (1-2\hat{e}_{k,n})\lambda_n
    }{
        \sum_{n=1}^{N}|\lambda_n|
    }
    \\
    &=
    \frac{A-2W_k}{D},
\end{split}
\end{equation}
where
\begin{equation}
    A=\sum_{n=1}^{N}\lambda_n,
    \qquad
    D=\sum_{n=1}^{N}|\lambda_n|.
\end{equation}
For the low-noise DEMs considered here, the prior error probabilities
satisfy $p_n<1/2$, ensuring $D>0$. This score lies in $[-1,1]$, providing a bounded range for score comparisons and numerical tolerances. Because $A$ and $D$ are shared by all instances, maximizing $\mathcal{S}(\hat{\bm{e}}_k)$ is equivalent to minimizing $W_k$ and hence maximizing the probability under the merged DEM among the candidate solutions being compared. The precision of the underlying accumulation depends on the arithmetic format and reduction implementation.

For the \textbf{DEGEN mode}, the SM provides the reduced log-likelihood
\begin{equation}
    \ell_k
    =
    -W_k
    =
    -\sum_{n=1}^{N}\hat{e}_{k,n}\lambda_n.
\end{equation}
This quantity equals $\ln P_{\mathrm{DEM}}(\hat{\bm{e}}_k)$ up to the common additive constant $C$. Omitting $C$ preserves both individual candidate comparisons and comparisons between probability sums over logical equivalence classes, since it multiplies every class weight by the same factor. The DU aggregates the reduced log-likelihoods of distinct converged candidate solutions within each logical equivalence class using LogSumExp, as described in Sec.~\ref{subsect_decision_unit}. This aggregation accounts for the probability mass represented by the discovered candidate solutions and approximates the full equivalence-class probability.

The BEST score and the reduced log-likelihood are affinely related:
\begin{equation}
    \mathcal{S}(\hat{\bm{e}}_k)
    =
    \frac{A+2\ell_k}{D},
    \qquad
    \ell_k
    =
    \frac{D\,\mathcal{S}(\hat{\bm{e}}_k)-A}{2}.
\end{equation}
Consequently, they induce the same ordering of individual candidate solutions. However, their direct use as LogSumExp inputs is not interchangeable: rescaling log-likelihoods changes the relative contributions of candidate solutions to a class probability sum and can change the selected class. A normalized BEST score can be used for DEGEN aggregation only after restoring the log-likelihood scale through the inverse transformation above. Providing $\ell_k$ directly makes this probabilistic interpretation explicit.

Both scoring forms can be obtained by computing the weighted sum $W_k$ only once. The original LLRs, $A$, $D$, and $1/D$ can be precomputed. Online scoring then requires a selective sum of original LLRs followed by a sign change or an affine transformation. These operations are suitable for parallel hardware implementation. With bounded-fan-in arithmetic, a balanced reduction tree has $O(\log N)$ depth; for a fixed decoding DEM, the SM can be implemented as a fixed-latency pipeline.

\subsection{Decision unit -- two decoding modes}
\label{subsect_decision_unit}

Once the outputs of all $K$ instances are available, the DU combines them to produce a logical prediction. Let
\begin{equation}
    \mathcal{I}=\{k\in\{1,\ldots,K\}\mid f_k=1\}
\end{equation}
denote the set of instances whose estimates satisfy the measured syndrome. When $\mathcal{I}$ is nonempty, the DU applies one of the following two decision rules. For candidates indexed by $\mathcal{I}$, the logical-observable labels $\mathcal{L}_k$ identify their logical equivalence classes for the measured syndrome. The DU therefore uses these labels both to group converged candidates and to represent the final logical prediction.

\textbf{BEST mode.}
The DU selects a converged candidate with the highest normalized score and returns its logical equivalence class:
\begin{equation}
    k^\star \in
    \underset{k\in\mathcal{I}}{\arg\max}\,
    \mathcal{S}(\hat{\bm{e}}_k),
    \qquad
    \hat{\mathcal{L}}_{\mathrm{final}}
    =\mathcal{L}_{k^\star}.
\end{equation}
As shown in Sec.~\ref{sec:scoring_module}, the normalized score preserves the ordering of candidate solutions by their probability under the merged DEM. BEST therefore returns the class containing the most probable converged candidate solution under this DEM.

\textbf{DEGEN Mode.}
For a given syndrome, distinct error patterns may belong to the same logical equivalence class. Their probabilities all contribute to the probability mass of this class\cite{iyer2015hardness,bravyi2014efficient}. DEGEN aggregates the contributions of the distinct converged candidate solutions found by Comp-BP.

For each represented class $\mathcal{L}$, the DU forms the set
\begin{equation}
    \mathcal{U}_{\mathcal{L}}
    =
    \bigl\{
        \hat{\bm{e}}_k
        \mid k\in\mathcal{I},\
        \mathcal{L}_k=\mathcal{L}
    \bigr\}.
\end{equation}
Multiple instances that return the same error vector $\hat{\bm{e}}_k$ contribute once, while distinct vectors in the same class each contribute their own probability.

Using the reduced log-likelihood
$\ell(\hat{\bm{e}}_k)=\ell_k=-W_k$
from Sec.~\ref{sec:scoring_module}, the DU computes
\begin{equation}
    G(\mathcal{L})
    =
    \ln\!\sum_{\hat{\bm{e}}\in\mathcal{U}_{\mathcal{L}}}
    \exp\!\bigl(\ell(\hat{\bm{e}})\bigr).
\end{equation}
Since $\ln P_{\mathrm{DEM}}(\hat{\bm{e}})=C+\ell(\hat{\bm{e}})$, the log-probability mass of the discovered candidate solutions in class $\mathcal{L}$ is $C+G(\mathcal{L})$. The offset $C$ is common to all classes and cancels in their comparison. The same class score can be recovered from the normalized BEST scores using the constants $A$ and $D$ defined in Sec.~\ref{sec:scoring_module}:
\begin{equation}
    G(\mathcal{L})
    =
    -\frac{A}{2}
    +
    \ln\!\sum_{\hat{\bm{e}}\in\mathcal{U}_{\mathcal{L}}}
    \exp\!\left(\frac{D}{2}\mathcal{S}(\hat{\bm{e}})\right).
\end{equation}
The factor $D/2$ restores the log-likelihood scale before exponentiation. Using $\ell_k$ directly preserves the relative probabilities assigned to distinct candidate solutions by the merged DEM.

The final logical prediction is
\begin{equation}
    \hat{\mathcal{L}}_{\mathrm{final}}
    \in
    \underset{\mathcal{L}:\,\mathcal{U}_{\mathcal{L}}\neq\varnothing}
    {\arg\max}\,
    G(\mathcal{L}).
\end{equation}
Several distinct candidate solutions in one class can therefore outweigh the most probable individual candidate in another class. The class comparison uses the probability mass represented by the discovered candidate solutions, which approximates the sum over all syndrome-consistent error patterns in each class.

If $\mathcal{I}=\varnothing$, both modes report nonconvergence and return $\hat{\mathcal{L}}_{\mathrm{final}}=\mathcal{L}_1$ as a fallback logical-observable prediction. In this case, $\mathcal{L}_1$ is treated only as a tentative prediction from the first instance.

\section{Benchmarks}
\label{sec:benchmarks}
We benchmark Comp-BP on surface, color, gross, and two-gross codes. The surface-code circuits were generated using Stim~\cite{gidney2021stim} with depolarizing noise at a physical error rate of $p=0.003$. For the remaining codes, we use circuits from the test-data collection of the publicly available Relay-BP repository~\cite{relay_repository}: \texttt{superdense\_color\_code\_memory\_Z} for the color code at $p=0.003$, \texttt{bicycle\_bivariate\_144\_12\_12\_memory\_Z} for the gross code at $p=0.003$, and \texttt{bicycle\_bivariate\_288\_12\_18\_memory\_Z} for the two-gross code at $p=0.004$. For the experimental benchmarks, we use the surface-code memory datasets and corresponding noise models for Google's Willow processor reported in Ref.~\cite{google2025belowthreshold}, together with the surface-code memory and logical-operation datasets and corresponding noise models for the Zuchongzhi~3.2 processor reported in Refs.~\cite{he2025experimental,lin2026surfaceoperations}. All Comp-BP benchmarks reported in this section use the XYZ-decoding formulation of Relay-BP~\cite{muller2025improved}. The full detector syndrome is processed jointly using the Tanner-graph construction described in Sec.~\ref{sec:tanner_graph}. To accelerate these benchmarks, we ran the BP instances of Comp-BP on multiple RTX 5090 GPUs.

The simulated memory benchmarks described above use logical $Z$-basis circuits, and their decoding accuracy is evaluated using the predicted flips of the logical $Z$ observables. For shot $j$, let $\boldsymbol{\ell}_{Z,j},\widehat{\boldsymbol{\ell}}_{Z,j}\in\mathrm{GF}(2)^Q$ denote the actual and predicted logical-observable flip vectors, respectively, where $Q$ is the number of tracked logical observables defined in Sec.~\ref{sec:tanner_graph}. The predicted vector $\widehat{\boldsymbol{\ell}}_{Z,j}$ corresponds to the DU output $\hat{\mathcal{L}}_{\mathrm{final}}$ for shot $j$. A shot is counted as a $Z$-basis block failure if at least one logical observable is predicted incorrectly. The measured $Z$-basis block error rate is
\begin{equation}
    \mathrm{LER}_Z
    = \frac{N_{\mathrm{fail},Z}}{N_{\mathrm{shots}}},
    \qquad
    N_{\mathrm{fail},Z}
    = \sum_{j=1}^{N_{\mathrm{shots}}}
    \mathbf{1}\!\left\{
        \widehat{\boldsymbol{\ell}}_{Z,j}
        \ne \boldsymbol{\ell}_{Z,j}
    \right\},
    \label{eq:z_block_ler}
\end{equation}
where $N_{\mathrm{shots}}$ is the total number of evaluated shots. Each failed shot contributes once to $N_{\mathrm{fail},Z}$. For these simulated memory benchmarks, we define the LER as
\begin{equation}
    \mathrm{LER}
    \equiv \mathrm{LER}_Z
    = \frac{N_{\mathrm{fail},Z}}{N_{\mathrm{shots}}}.
    \label{eq:block_ler}
\end{equation}

For a memory experiment containing $r$ QEC cycles, we estimate the effective LER per cycle in the low-error regime as
\begin{equation}
    \mathrm{LER}_{\mathrm{cycle}}
    \approx \frac{\mathrm{LER}}{r}
    = \frac{\mathrm{LER}_Z}{r}.
    \label{eq:ler_per_cycle}
\end{equation}
The same LER definition and low-error per-cycle approximation are used for the experimental memory datasets, with logical-observable prediction errors evaluated in the corresponding preparation and measurement basis.

For the experimental logical-operation benchmarks, we evaluate the LER separately for each logical gate and input-state/readout-basis configuration using a tracked logical observable with a deterministic ideal outcome. Let $m_j^{\mathrm{dec}}\in\{-1,+1\}$ denote the decoded logical-observable outcome for shot $j$, and let $m_j^{\mathrm{ideal}}\in\{-1,+1\}$ denote its ideal value. The logical-operation LER is defined as
\begin{equation}
    \mathrm{LER}_{\mathrm{op}}
    = \frac{N_{\mathrm{fail,op}}}{N_{\mathrm{shots}}},
    \qquad
    N_{\mathrm{fail,op}}
    = \sum_{j=1}^{N_{\mathrm{shots}}}
    \mathbf{1}\!\left\{
        m_j^{\mathrm{dec}}\ne m_j^{\mathrm{ideal}}
    \right\}.
    \label{eq:logical_operation_ler}
\end{equation}
For CNOT experiments, the tracked observable may be a joint logical parity, and correctness is assessed against its ideal deterministic value. All evaluated shots are included, without post-selection. This LER characterizes the decoded logical-observable error probability of the complete experimental circuit; no factor of two or normalization by the number of QEC cycles is applied.

The parameter settings used for all decoders included in the comparisons are provided in Appendix~\ref{app:decoder_settings}.

\subsection{Optimization of Memory-Factor Sampling Intervals}
\label{sec:alpha_optimization}

As in Relay-BP, the sampling intervals of the memory factors $\alpha$ used in Comp-BP can be optimized through heatmap scanning. For comparison, the parameter searches also include sampling intervals containing negative memory factors. The intervals ultimately adopted for Comp-BP contain no negative factors. We denote a memory-factor sampling interval by $[a,b]$ and parameterize it by its center $c=(a+b)/2$ and width $w=b-a$. The memory factors are sampled uniformly from $[a,b]=[c-w/2,c+w/2]$. Throughout this subsection, square brackets specify the sampling-interval endpoints, whereas $(c,w)$ specifies a point in the optimization parameter space. Ideally, a heatmap used to tune a Comp-BP decoder comprising $K$ BP instances should be obtained using the same ensemble size $K$. However, without a fully parallel hardware implementation, generating such heatmaps for large decoding problems, such as surface codes with $r=d=11$, becomes extremely time-consuming when the ensemble contains hundreds of BP instances. To reduce this computational cost, we adopt two strategies. All heatmap scans and BO searches reported in this work are performed in BEST mode with the monitor--switch disabled.

\begin{figure*}[!t]
    \centering
    \includegraphics[width=1\linewidth]{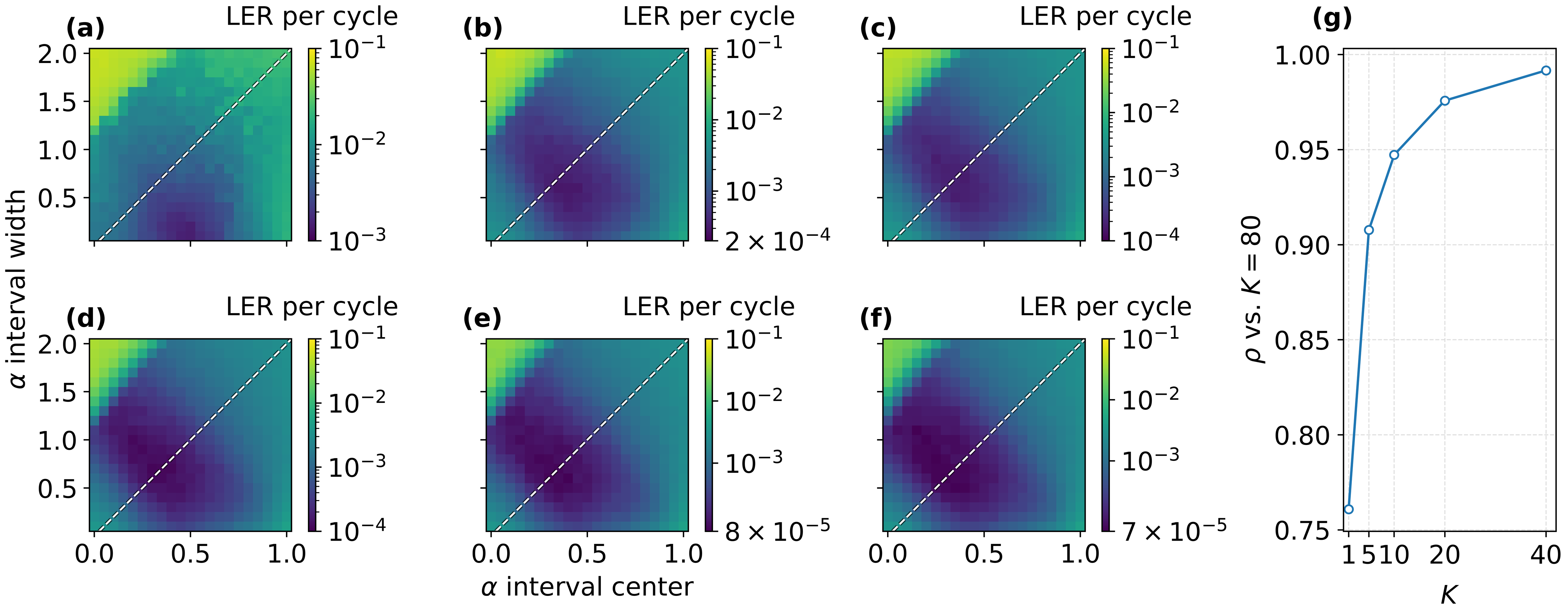}
    \caption{Comp-BP heatmaps for the surface code with $d=r=7$ at different ensemble sizes $K$. The white dashed line marks $c-w/2=0$, separating sampling intervals that contain negative memory factors from those that do not. Each heatmap point is evaluated using $10^5$ shots with a maximum iteration budget of $T_{\max}=200$. (a)--(f) correspond to $K=1,5,10,20,40,80$, respectively. (g) Spearman rank correlation $\rho$ between the LER values over the common sampling-interval grid at each $K$ and the corresponding values at $K=80$.}
    \label{fig:heatmap_d7_ensembel_size}
\end{figure*}

\begin{figure*}[!t]
    \centering
    \includegraphics[width=1\linewidth]{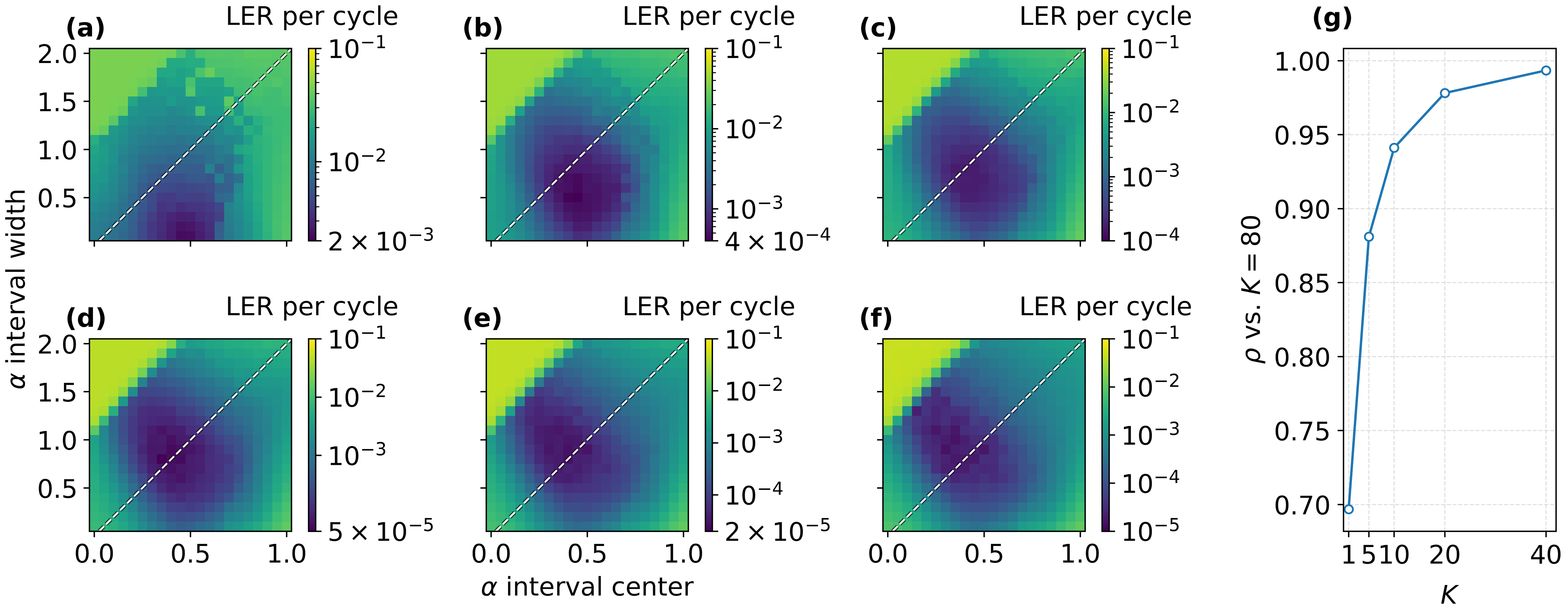}
    \caption{Comp-BP heatmaps for the surface code with $d=r=11$. The meaning of the white dashed line and the configurations are the same as in Fig.~\ref{fig:heatmap_d7_ensembel_size}. (a)--(f) correspond to $K=1,5,10,20,40,80$, respectively. (g) Spearman rank correlation $\rho$ between the LER values over the common sampling-interval grid at each $K$ and the corresponding values at $K=80$. }
    \label{fig:heatmap_d11_ensembel_size}
\end{figure*}

First, we use heatmaps obtained with smaller ensembles to approximate those of larger ensembles. To assess the validity of this approximation, we examine how the Comp-BP heatmaps vary with the number of BP instances for surface codes with $r=d\in\{7,11\}$. As shown in Fig.~\ref{fig:heatmap_d7_ensembel_size} and Fig.~\ref{fig:heatmap_d11_ensembel_size}, the overall heatmap profiles remain nearly unchanged for $K>20$. These observations support using heatmaps obtained with moderate ensemble sizes to guide the selection of memory-factor sampling intervals for larger ensembles.

\begin{figure}[!htb]
    \centering
    \includegraphics[width=0.7\linewidth]{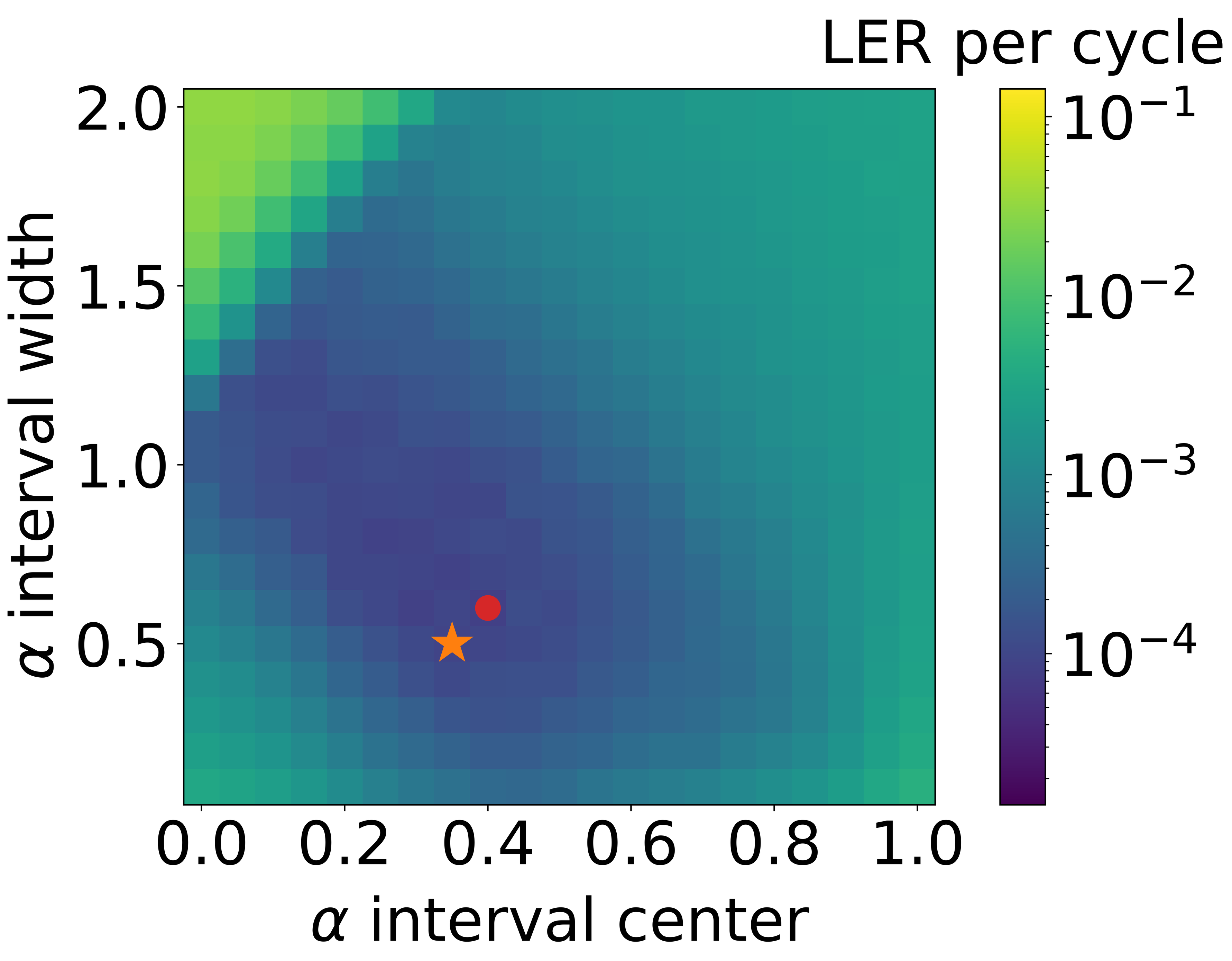}
    \caption{Comparison of the best sampling intervals identified by heatmap scanning and BO for the surface code with $d=r=7$. The red dot marks $(c,w)=(0.4,0.6)$, corresponding to the interval $[0.1,0.7]$ selected by heatmap scanning. The orange star marks $(c,w)=(0.35,0.5)$, corresponding to the interval $[0.1,0.6]$ selected by BO. All data points are evaluated with $K=40$, and the remaining settings are the same as in Fig.~\ref{fig:heatmap_d7_ensembel_size}.}
    \label{fig:bo_heatmap_d7}
\end{figure}

Second, we employ Bayesian optimization (BO)\cite{mockus1978, snoek2012practical} as an alternative to full heatmap scanning. The optimization procedure is described in Appendix~\ref{app:bo}. To evaluate this approach, we compare the optimal memory-factor sampling intervals identified by BO with those obtained through heatmap scanning for the surface code with $r=d=7$. The comparison presented in Fig.~\ref{fig:bo_heatmap_d7} supports BO as an effective alternative to full heatmap scanning for parameter tuning.

\begin{figure}[!htb]
    \centering
    \includegraphics[width=1\linewidth]{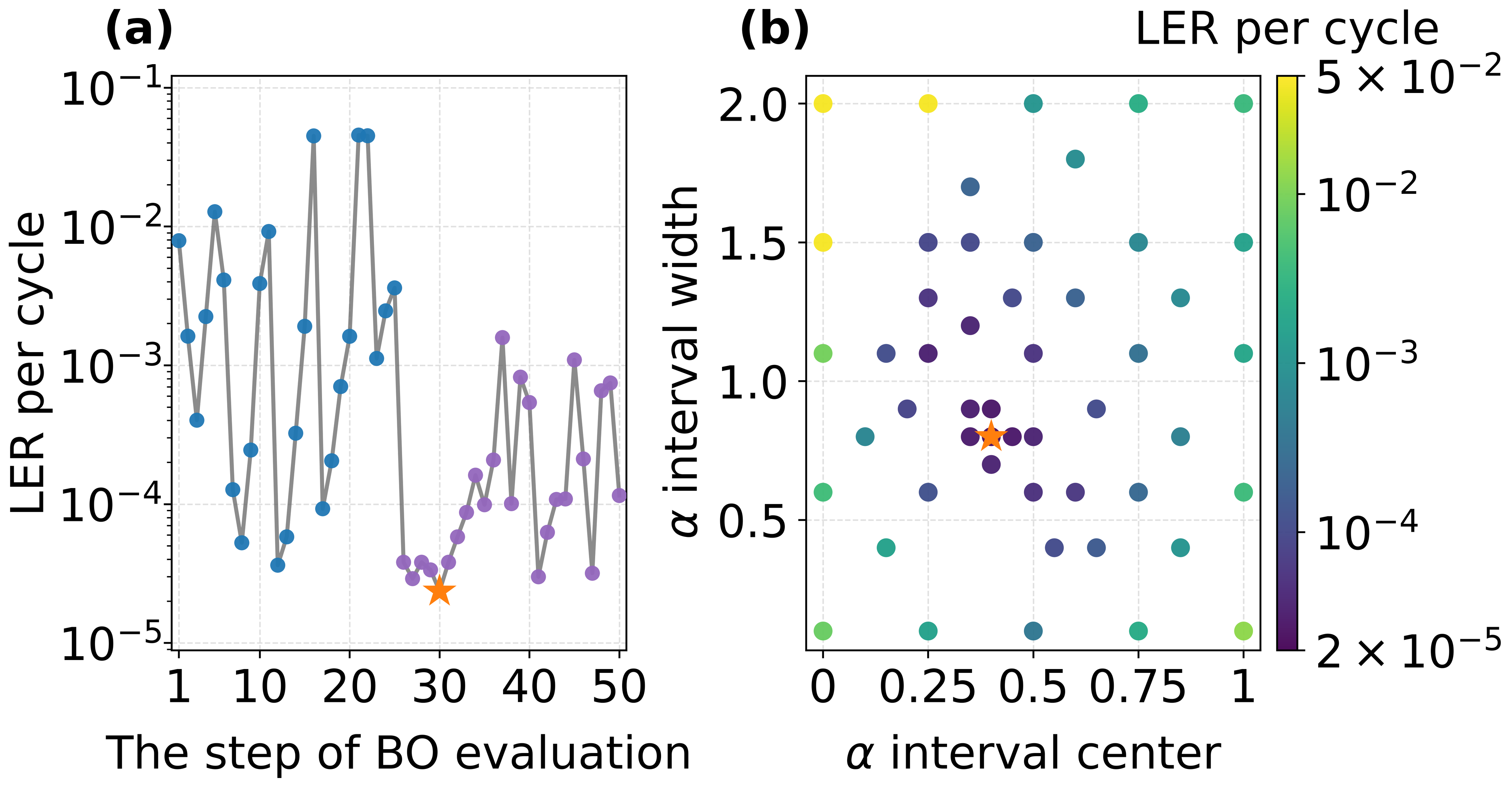}
    \caption{BO of the memory-factor sampling interval for the surface code with $d=r=11$ and a maximum BP iteration budget of $T_{\max}=200$. Each evaluation uses $K=40$ and $10^5$ shots. The orange star marks the selected sampling interval $[0,0.8]$, corresponding to $(c,w)=(0.4,0.8)$. (a) LER at each BO evaluation. (b) Evaluated points in the $(c,w)$ parameter space, with colors indicating the LER.}
    \label{fig:bo_surface_code}
\end{figure}

\begin{figure}[!htb]
    \centering
    \includegraphics[width=1\linewidth]{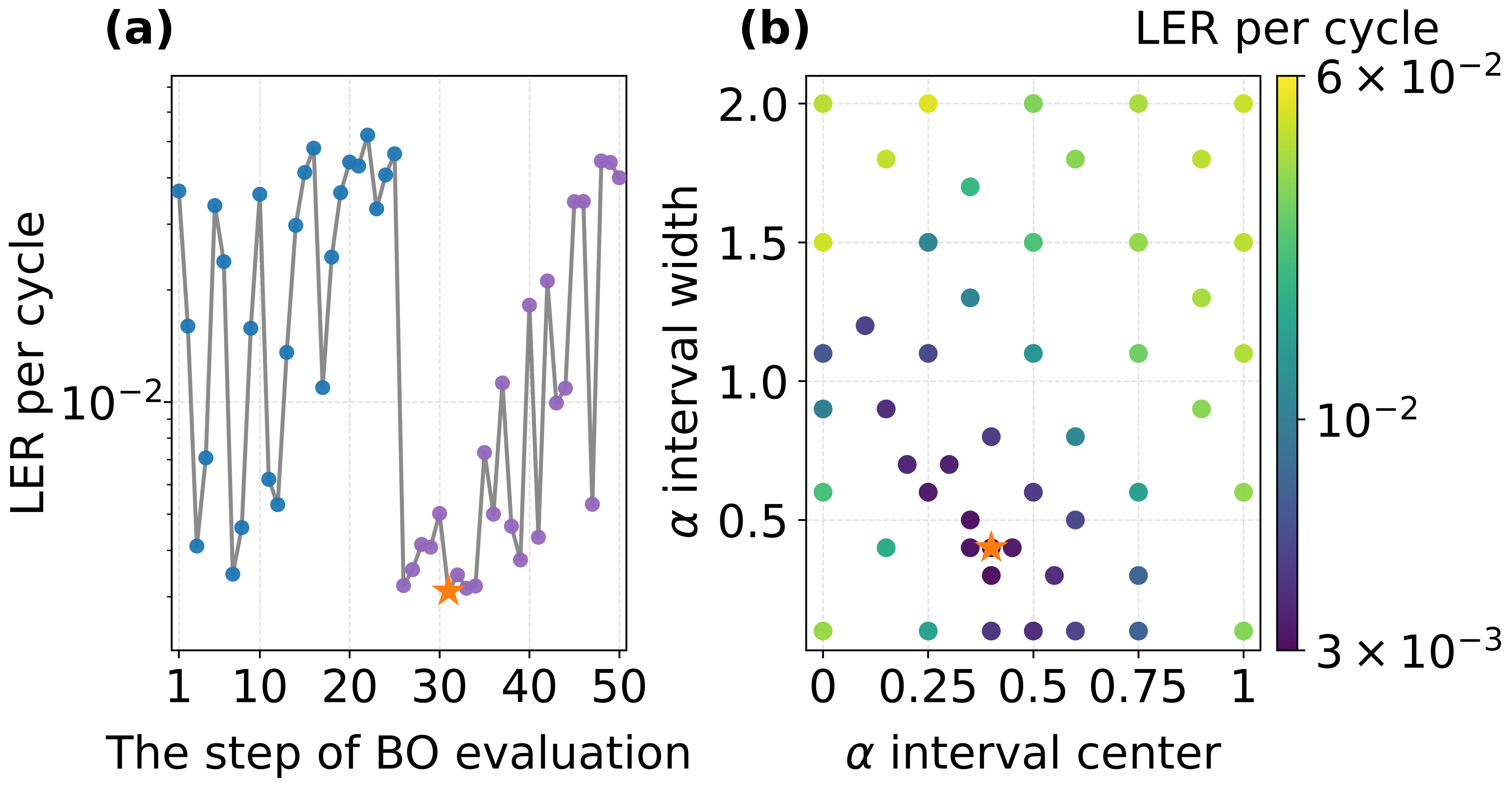}
    \caption{BO of the memory-factor sampling interval for the color code with $d=r=7$ and $T_{\max}=300$. Other evaluation configurations and plotting conventions are the same as in Fig.~\ref{fig:bo_surface_code}. The orange star marks the selected sampling interval $[0.2,0.6]$, corresponding to $(c,w)=(0.4,0.4)$. (a) LER at each BO evaluation. (b) Evaluated points in the $(c,w)$ parameter space, with colors indicating the LER.}
    \label{fig:bo_color_code}
\end{figure}

\begin{figure}[!htb]
    \centering
    \includegraphics[width=1\linewidth]{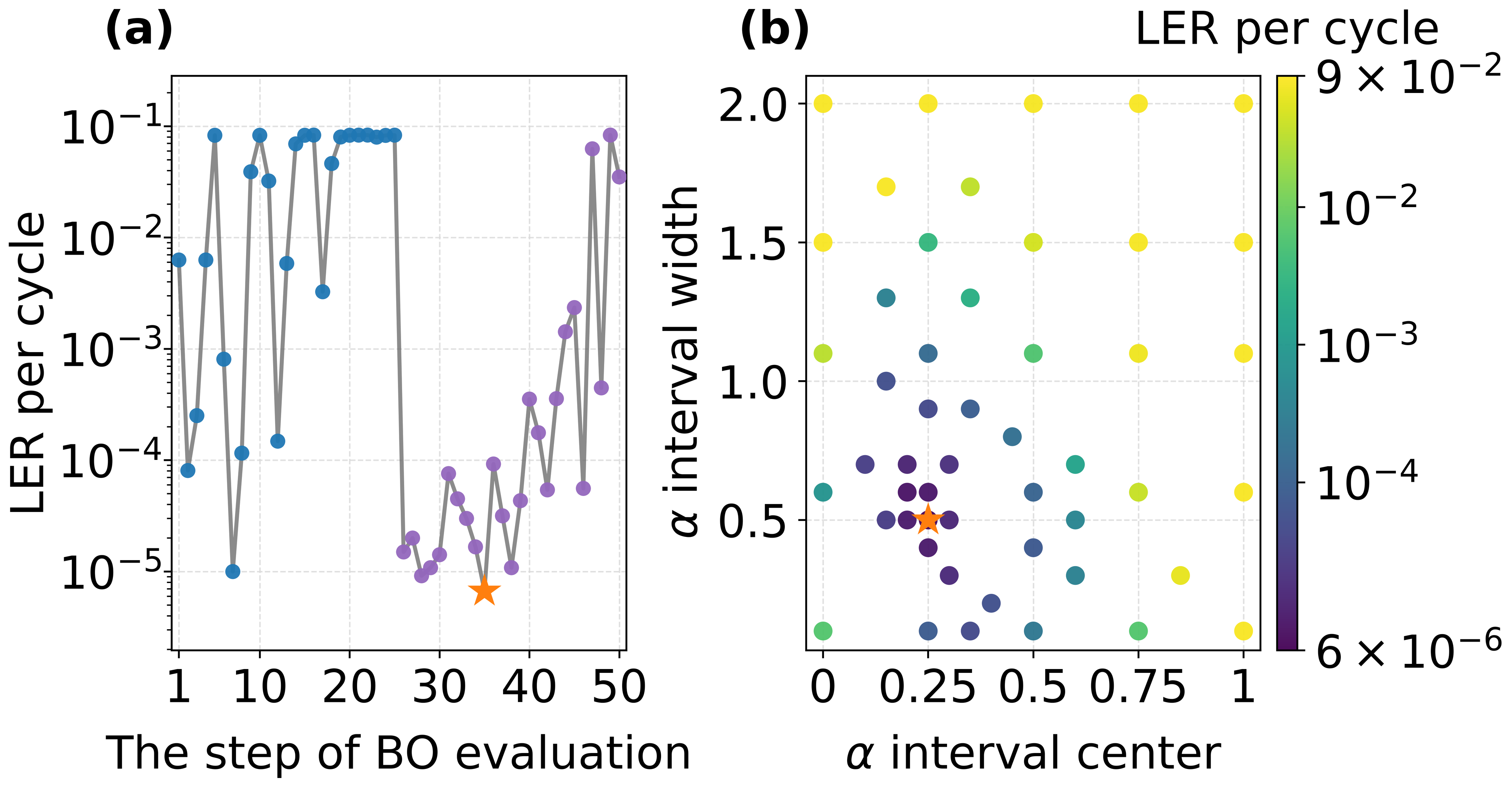}
    \caption{BO of the memory-factor sampling interval for the gross code with $T_{\max}=300$.  Other evaluation configurations and plotting conventions are the same as in Fig.~\ref{fig:bo_surface_code}. The orange star marks the selected sampling interval $[0,0.5]$, corresponding to $(c,w)=(0.25,0.5)$. (a) LER at each BO evaluation. (b) Evaluated points in the $(c,w)$ parameter space, with colors indicating the LER.}
    \label{fig:bo_gross_code}
\end{figure}

\begin{figure}[!htb]
    \centering
    \includegraphics[width=1\linewidth]{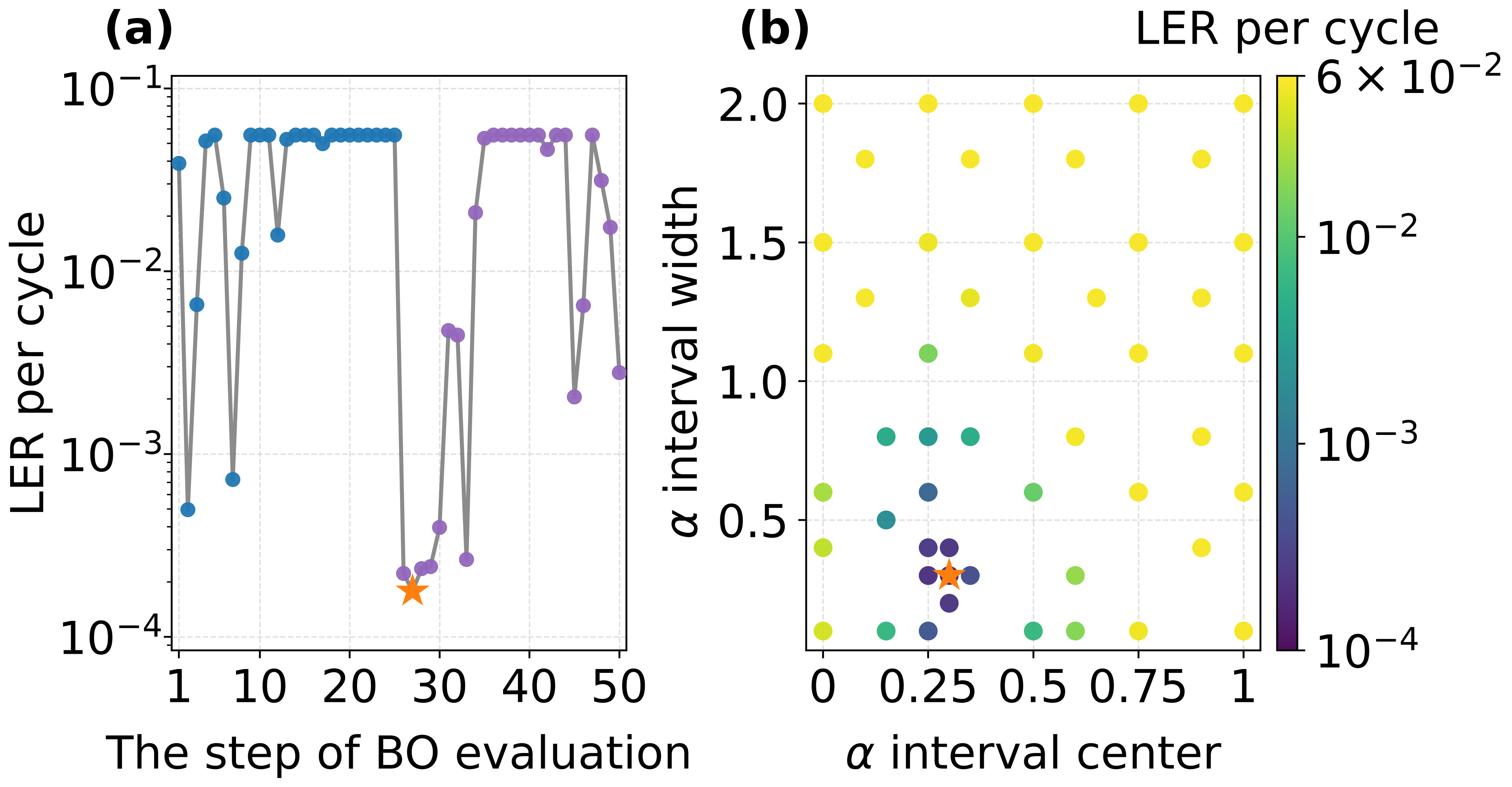}
    \caption{BO of the memory-factor sampling interval for the two-gross code with $T_{\max}=350$. Each evaluation uses $10^5$ shots. Other evaluation configurations and plotting conventions are the same as in Fig.~\ref{fig:bo_surface_code}. The orange star marks the selected sampling interval $[0.15,0.45]$, corresponding to $(c,w)=(0.3,0.3)$. (a) LER at each BO evaluation. (b) Evaluated points in the $(c,w)$ parameter space, with colors indicating the LER.}
    \label{fig:bo_2_gross_code}
\end{figure}

Based on these two strategies, we use BO with $K=40$ BP instances to determine the $\alpha$ sampling intervals in all subsequent experiments, replacing heatmap scans at the full ensemble size. We then apply this procedure to four code configurations: the surface code with $r=d=11$, and the color code with $r=d=7$, gross code ($[[144, 12, 12]]$), and two-gross code ($[[288, 12, 18]]$). The results are shown in Fig.~\ref{fig:bo_surface_code} -- Fig.~\ref{fig:bo_2_gross_code}. 

\subsection{Selection of Iteration Budgets}
\label{sec:iterations}

\begin{figure}[!htb]
    \centering
    \includegraphics[width=1\linewidth]{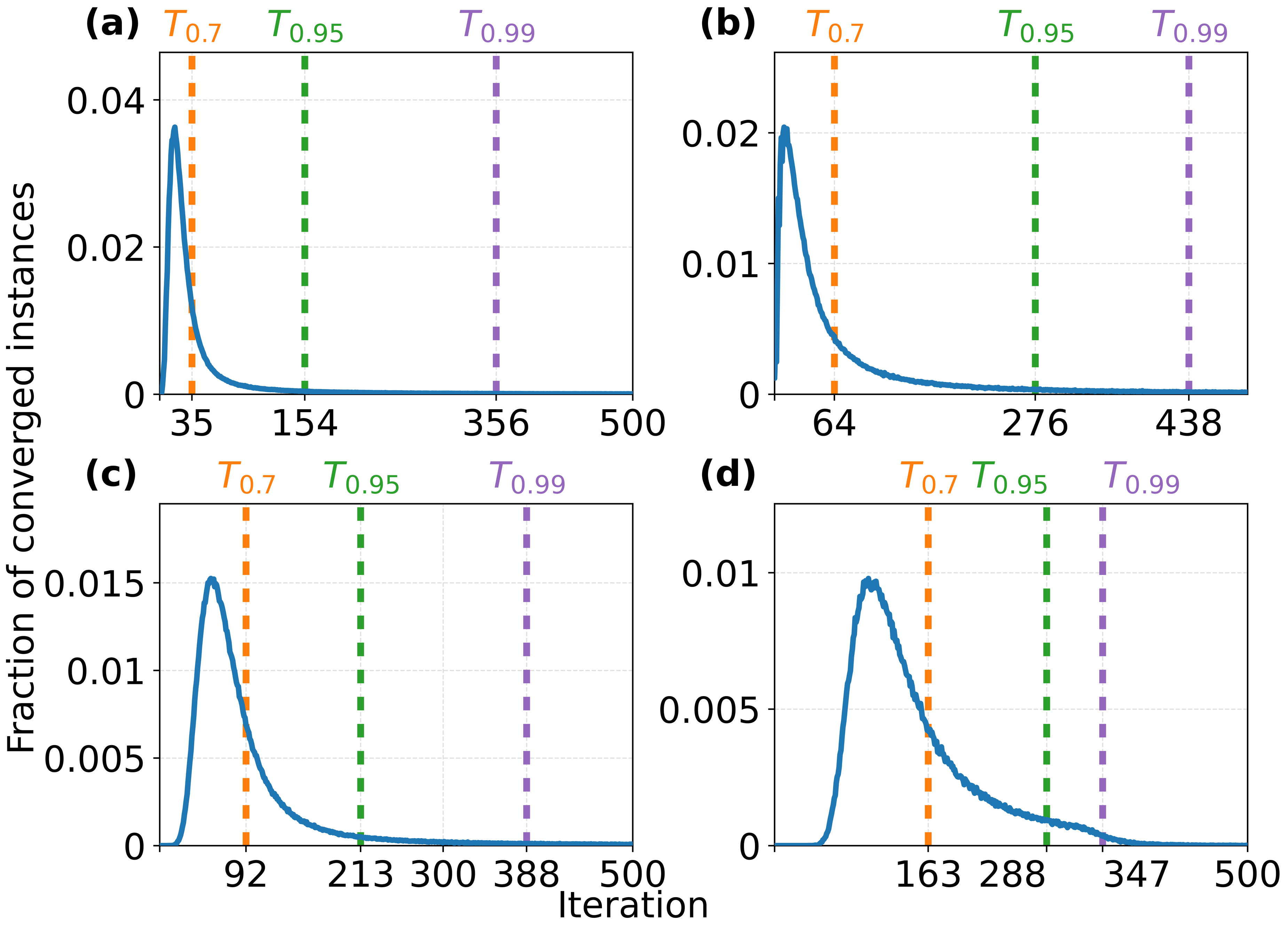}
    \caption{Iteration-count distributions for different codes. For each code, the memory factors are sampled from the best interval found by BO. Each distribution is obtained from $2.5\times10^4$ shots using Comp-BP with $K=40$ BP instances and a maximum iteration budget of $T_{\max}=500$. The distribution is pooled over all $K$ instances and all shots. Only instances that converge within 500 iterations contribute to the histogram, which is normalized by the total number of converged instances. $T_{0.7}$, $T_{0.95}$, and $T_{0.99}$ denote the 70th, 95th, and 99th percentiles of the observed iteration-count distribution, respectively. (a) surface code with $d=r=11$, (b) color code with $d=r=7$, (c) gross code with $d=r=12$, (d) two-gross code with $d=r=18$.}
    \label{fig:iterations}
\end{figure}

To determine the maximum iteration budget and the monitor--switch interval for each BP instance, we recorded the iteration counts of individual EWAInit-BP instances for each code with monitor--switch disabled, as shown in Fig.~\ref{fig:iterations}. We set the monitor--switch interval to the smallest multiple of five strictly greater than $T_{0.7}$:
\begin{equation}
    T_{\mathrm{monitor}}
    =
    5\left\lceil\frac{T_{0.7}+1}{5}\right\rceil.
\end{equation}
We set the maximum iteration budget to three times the monitor--switch interval:
\begin{equation}
    T_{\max}
    =
    3T_{\mathrm{monitor}}.
\end{equation}
According to Fig.~\ref{fig:iterations}, we set the maximum iteration budgets to $T_{\max}=120$, $195$, $285$, and $495$ for the surface code with $r=d=11$, the color code with $r=d=7$, the gross code, and the two-gross code, respectively. The corresponding monitor--switch intervals are $T_{\mathrm{monitor}}=40$, $65$, $95$, and $165$, respectively. Under the timing model in Sec.~\ref{sec:estimation_latency}, these iteration budgets yield estimated processing times below $1\,\mu\mathrm{s}$ per QEC round for all four codes in both BEST and DEGEN modes, meeting the real-time decoding budget for superconducting quantum computing.

\begin{figure}[!htb]
    \centering
    \includegraphics[width=0.8\linewidth]{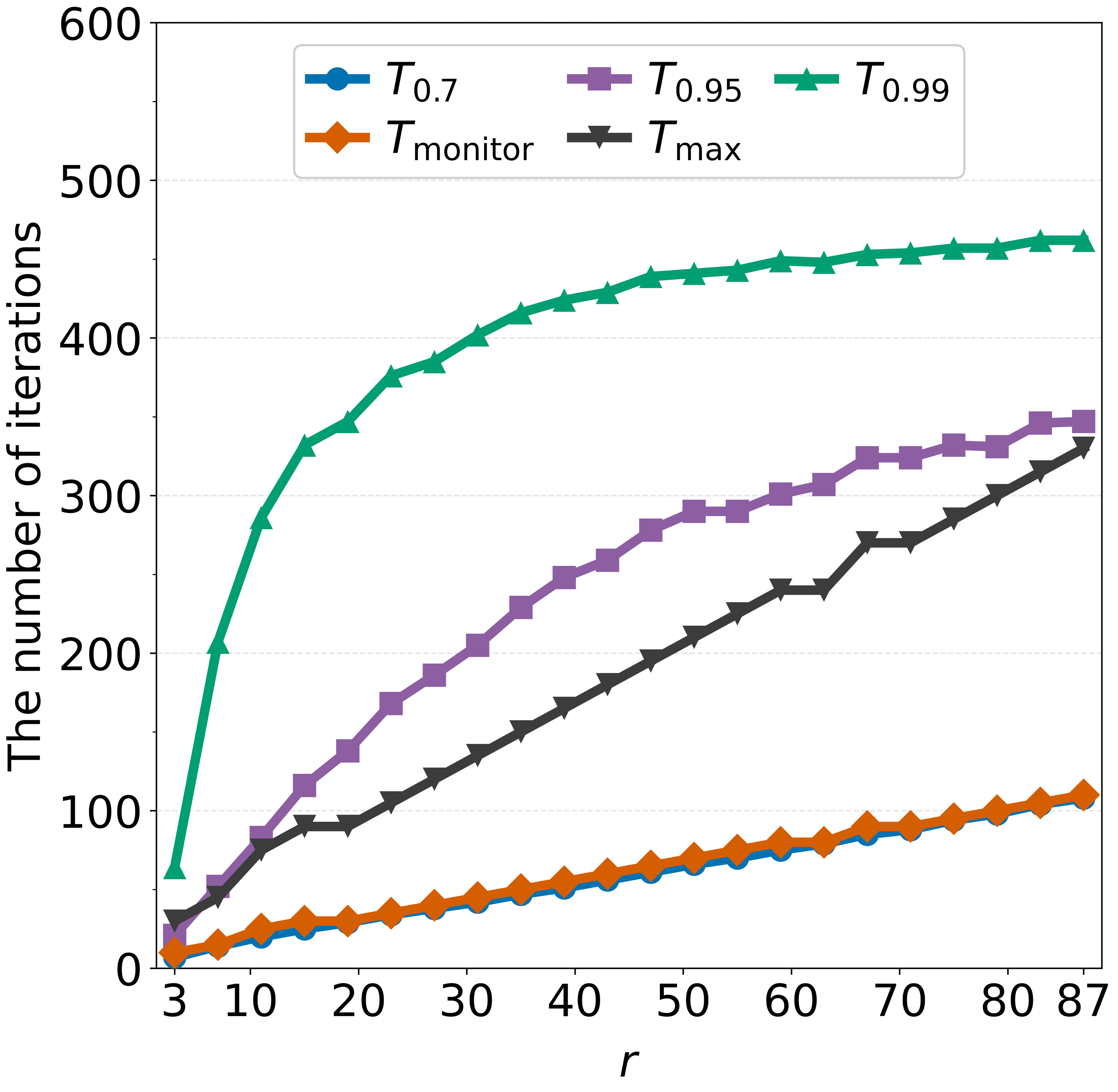}
    \caption{Iteration-count statistics for the $d=7$ surface code as a function of the number of QEC cycles $r$. The curves show the 70th, 95th, and 99th percentiles, together with the selected monitor--switch interval $T_{\mathrm{monitor}}$ and maximum iteration budget $T_{\max}$. The statistics are collected from $2.5\times10^5$ shots using Comp-BP with $K=40$ BP instances.}
    \label{fig:iter_with_r}
\end{figure}

\begin{figure}[!htb]
    \centering
    \includegraphics[width=0.8\linewidth]{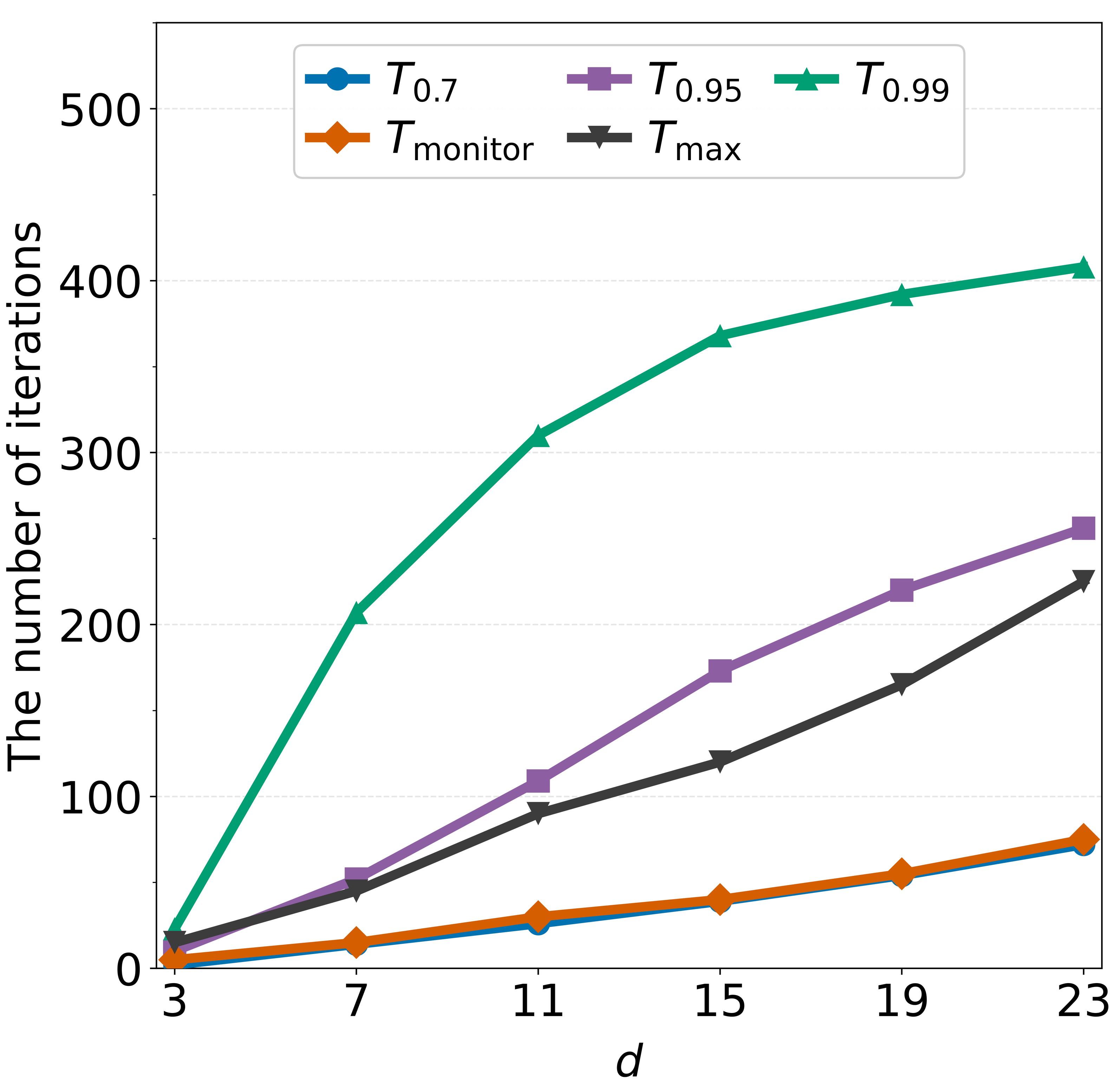}
    \caption{Iteration-count statistics for the surface code with $r=7$ as a function of the code distance $d$. The curve definitions and evaluation configurations are the same as in Fig.~\ref{fig:iter_with_r}.}
    \label{fig:iter_with_d}
\end{figure}

Furthermore, for surface code, to examine whether the number of iterations required by Comp-BP increases rapidly with the number of QEC cycles and the code distance—which would prevent its real-time performance from scaling with the cycle count—we evaluated the required iterations as a function of the number of cycles for the $d = 7$ surface code, and as a function of code distance with fixed $r=7$, as shown in Fig.~\ref{fig:iter_with_r} and Fig.~\ref{fig:iter_with_d}. 

Fig.~\ref{fig:iter_with_r} shows that the selected iteration budget $T_{\max}$ appears to grow linearly, or even sublinearly, with $r$ over the tested range $r\le90$. The ratio $T_{\max}/r$ does not exhibit a sustained increase. Under the fully parallel timing model in Sec.~\ref{sec:estimation_latency}, the estimated processing time per QEC round therefore remains within the real-time budget throughout this range.

Fig.~\ref{fig:iter_with_d} shows an approximately linear increase in $T_{\max}$ with code distance. For all tested surface-code distances up to $d=23$ at $r=7$, the selected iteration budget satisfies $T_{\max}<40r=280$. Under the iteration-budget selection rule above, $T_{\max}$ is a multiple of $15$, so this bound implies $T_{\max}\le270$. Including the SM and DU contributions estimated in Sec.~\ref{sec:estimation_latency}, this bound keeps the estimated processing time per QEC round below $1\,\mu\mathrm{s}$ in both BEST and DEGEN modes.

\subsection{Effects of Monitor--Switch, Decoding Mode, and Ensemble Size on Decoding Accuracy}
\label{sec:monitor_switch_ensemble_size_decoding_mode}

Table~\ref{tab:monitor_switch_convergence} shows the effect of the monitor--switch mechanism on the convergence of a single EWAInit-BP decoder. The mechanism increases the convergence probability while leaving the probability that a converged candidate belongs to the correct logical equivalence class nearly unchanged. These results support our motivation for introducing this mechanism in Sec.~\ref{sec:iteration_module}.

\begin{table*}[!t]
    \centering
    \caption{Convergence statistics of a single EWAInit-BP decoder with and without the monitor--switch. For each code, both settings are evaluated on the same $N_{\mathrm{shots}}=10^5$ shots. Here, $N_{\mathrm{conv}}$ denotes the number of shots for which decoding converges, and $N_{\mathrm{corr}}$ denotes the number for which the converged estimate belongs to the correct logical equivalence class. The final column reports the percentage of correct predictions among converged shots, $100N_{\mathrm{corr}}/N_{\mathrm{conv}}$.}
    \label{tab:monitor_switch_convergence}
    \begin{ruledtabular}
        \begin{tabular}{lcccc}
           Code & Monitor--switch & $N_{\mathrm{conv}}$ & $N_{\mathrm{corr}}$ & \begin{tabular}[c]{@{}c@{}} Correct logical prediction\\    among converged shots (\%) \end{tabular} \\
           \hline
            Surface code ($d=r=11$, $T_{\max}=120$) & Disabled & $72684$ & $72670$ & $99.981\%$ \\
                                                   & Enabled  & $86070$ & $86055$ & $99.983\%$ \\
            \hline
            Color code ($d=r=7$, $T_{\max}=195$)    & Disabled & $68568$ & $66842$ & $97.483\%$ \\
                                                   & Enabled  & $74695$ & $72582$ & $97.171\%$ \\
            \hline
            Gross code ($T_{\max}=285$)            & Disabled & $82861$ & $82836$ & $99.970\%$ \\
                                                   & Enabled  & $89636$ & $89606$ & $99.967\%$ \\
            \hline
            Two-gross code ($T_{\max}=495$)        & Disabled & $49052$ & $49052$ & $100.00\%$ \\
                                                   & Enabled  & $55593$ & $55593$ & $100.00\%$ \\
        \end{tabular}
    \end{ruledtabular}
\end{table*}

\begin{figure}[!htb]
    \centering
    \includegraphics[width=0.9\linewidth]{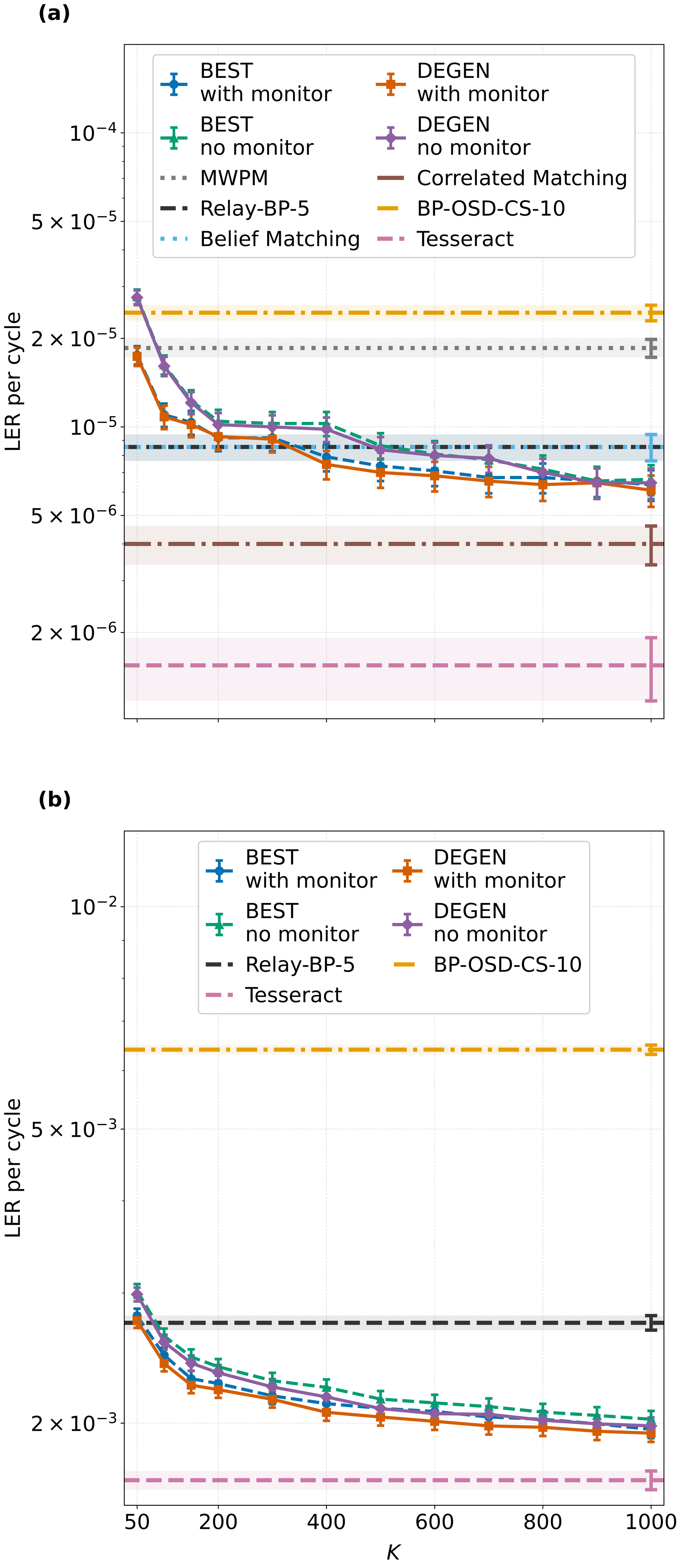}
    \caption{LER of Comp-BP versus ensemble size $K$. The maximum iteration budget $T_{\max}$ for each code is determined from the results in Sec.~\ref{sec:iterations}. Error bars represent the $1\sigma$ confidence intervals of the binomial distribution. (a) the surface code with $d=r=11$. Each data point is evaluated using the same $10^6$ shots with $T_{\max}=120$.  (b) the color code with $d=r=7$. Each data point is evaluated using the same $10^5$ shots with $T_{\max}=195$. }
    \label{fig:accuracy_vs_ensemble_size}
\end{figure}

Fig.~\ref{fig:accuracy_vs_ensemble_size} compares the decoding accuracy of Comp-BP under different  monitor--switch settings, decoding modes and ensemble sizes for the surface code with $d=r=11$ and the color code with $d=r=7$.

At a fixed ensemble size, enabling monitor--switch generally lowers the LER in both codes. DEGEN generally yields a lower LER than BEST, with a more consistent advantage for the color code. Combining DEGEN with monitor--switch usually provides the lowest observed LER. For a given target LER, these improvements can reduce the required ensemble size and hence the classical computational resource requirements. DEGEN matches the LER of BEST at $K=1000$ with $K\approx800$ for the $d=r=11$ surface code and $K\approx850$ for the $d=r=7$ color code, yielding estimated BP-stage resource savings of $20\%$ and $15\%$, respectively.

Across the four settings of Comp-BP, the LER generally decreases as $K$ increases, with no clear saturation observed within the tested range. In particular, with monitor--switch enabled, DEGEN already achieves a lower LER than Relay-BP-5 at $K \approx 350$ for the surface code and $K \approx 60$ for the color code.

\subsection{Accuracy Comparison with Other Decoders}
We compare Comp-BP with Relay-BP~\cite{muller2025improved}, BP-OSD~\cite{panteleev2021degenerate}, belief matching~\cite{PhysRevX.13.031007}, PyMatching~\cite{higgott2025sparse}, and Tesseract~\cite{grbic2026accelerating}. For both simulated and experimental datasets, we use the memory-factor sampling intervals obtained by BO in Sec.~\ref{sec:alpha_optimization} and set the ensemble size to $K=1000$. Although additional BO tuning specifically for the experimental datasets could further improve decoding accuracy, we use these intervals directly because they already suffice to demonstrate the accuracy advantage of Comp-BP. For the simulated datasets, $T_{\max}$ and $T_{\mathrm{monitor}}$ are selected based on the results in Sec.~\ref{sec:iterations}. For the experimental datasets, we determine these iteration budgets by applying the procedure described in Sec.~\ref{sec:iterations} to the experimental data. The resulting values are reported in Appendix~\ref{app:experimental_iteration_budgets}.

\begin{figure*}[!t]
    \centering
    \includegraphics[width=0.8\linewidth]{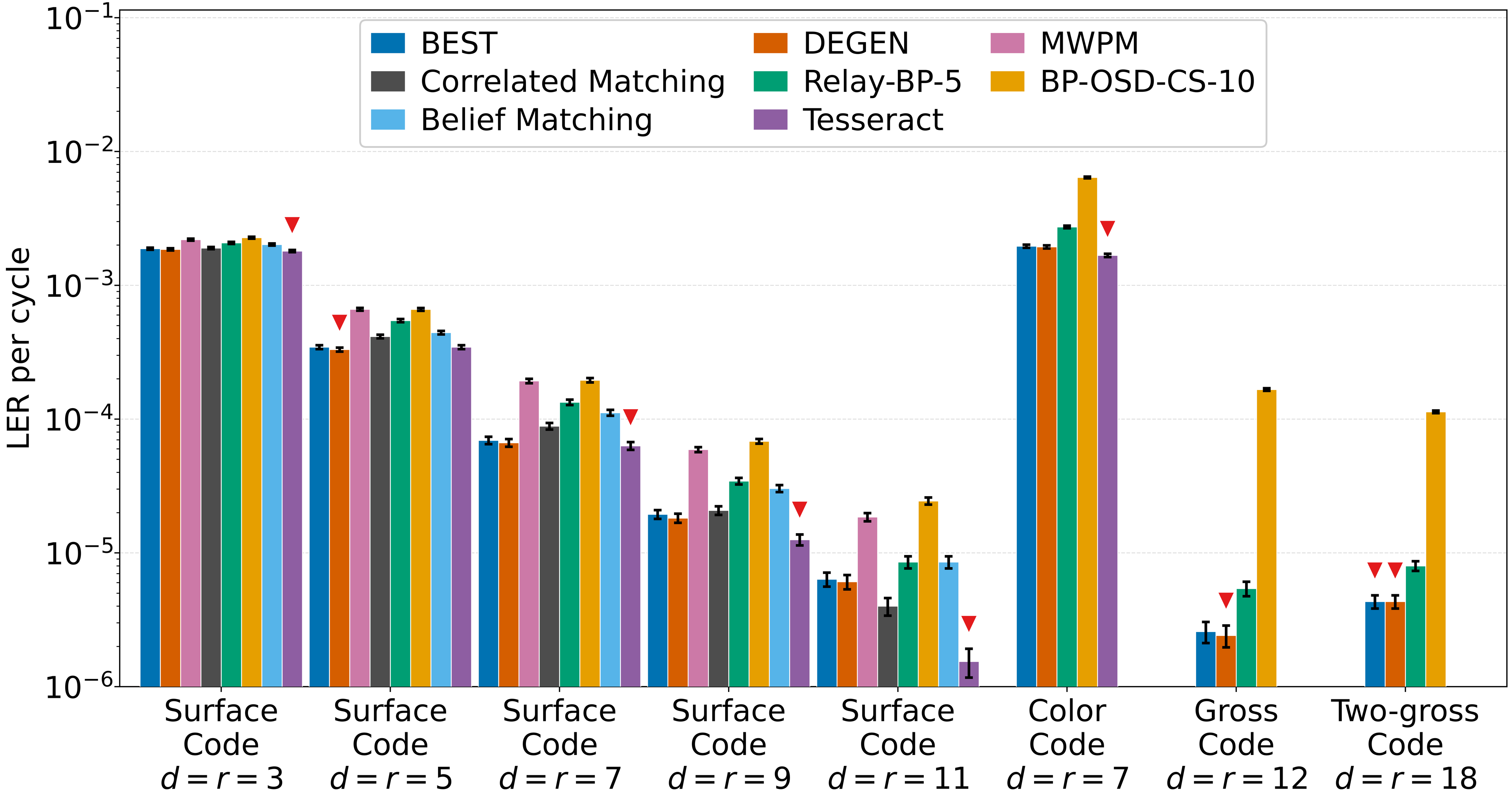}
    \caption{Comparison of decoding accuracy on simulated surface, color and gross codes at a physical error rate of $p=0.003$, and on two-gross code at $p=0.004$. The plotted configurations include surface codes with $d=r=3,5,7,9,11$, a color code with $d=r=7$, the gross code with $r=12$ and the two-gross code with $r=18$. Comp-BP is evaluated in BEST and DEGEN modes with $K=1000$. Bars show the LER per QEC cycle for the decoders indicated in the legend. Red inverted triangles mark the bars with the lowest LER in each group. Error bars indicate $1\sigma$ statistical uncertainties. We use \(5\times10^{5}\) shots for the surface codes with \(d=r=3,5,7\), \(10^{6}\) shots for the surface codes with \(d=r=9,11\) , gross code and two-gross code, and \(10^{5}\) shots for the color code.}
    \label{fig:accuracy_comparison_simulation_data}
\end{figure*}

Fig.~\ref{fig:accuracy_comparison_simulation_data} shows that
Comp-BP achieves lower LERs than Relay-BP-5 across the plotted
simulated benchmarks. DEGEN reduces the LER by approximately
$29\%$ for both the $d=r=11$ surface code and the $d=r=7$
color code, by $55\%$ for the $d=r=12$ gross code, and by $46\%$ for the $d
=r=18$ two-gross code. 
On the surface code, Comp-BP also outperforms BP-OSD, MWPM,
and belief matching. At larger surface-code distances, its
advantage over correlated matching narrows and is reversed
at $d=r=11$, while Tesseract's relative accuracy advantage
becomes more pronounced. This trend is consistent with the
need to increase the ensemble size as the decoding problem
grows to sustain Comp-BP's accuracy advantage, whereas
$K=1000$ is fixed throughout this comparison.

\begin{figure}[!htb]
    \centering
    \includegraphics[width=1\linewidth]{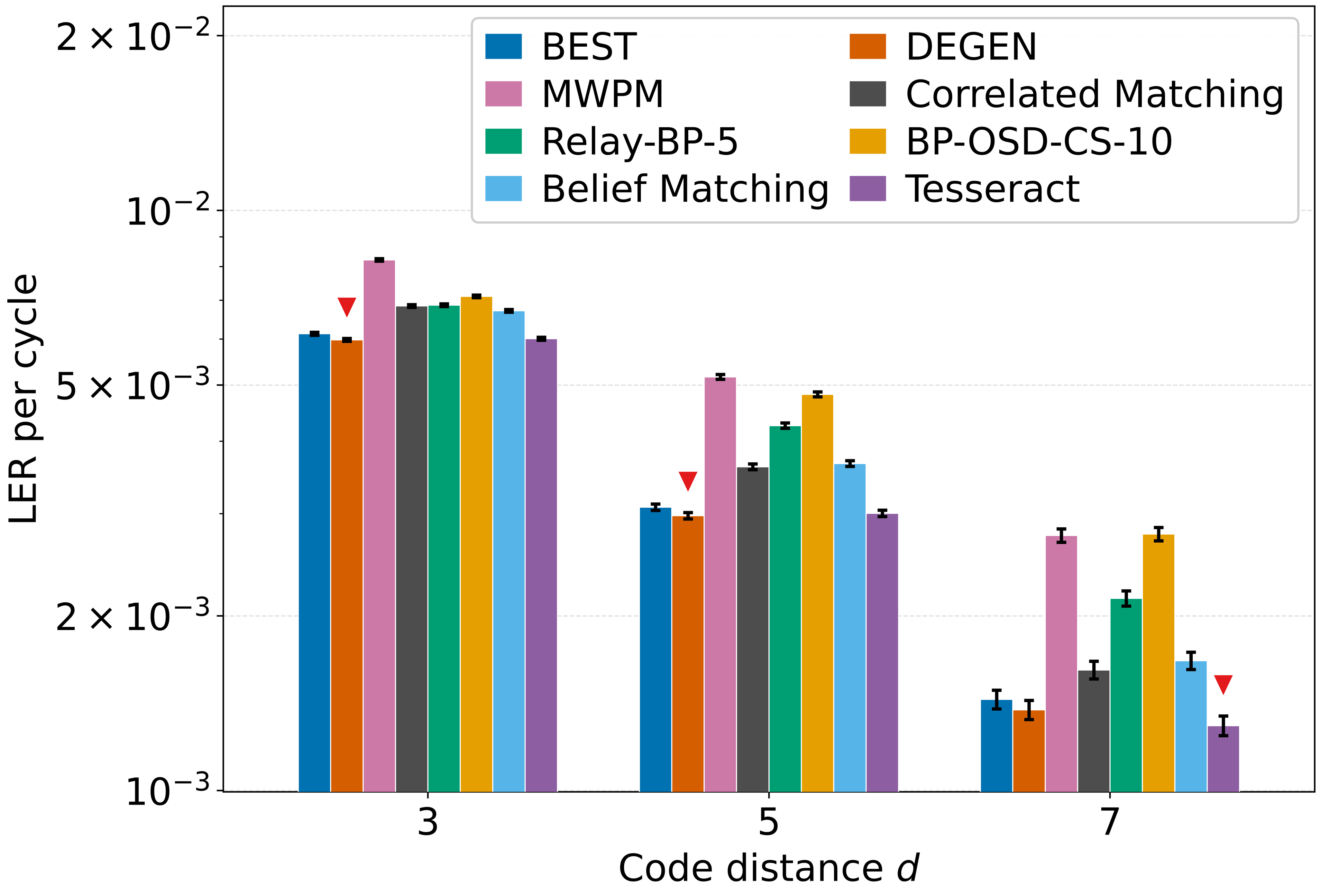}
    \caption{
        Comparison of decoding accuracy on experimental surface-code
        memory datasets from Google's Willow processor at code
        distances $d=3,5,7$.
        Comp-BP is evaluated in BEST and DEGEN modes with $K=1000$.
        The patch-dependent iteration budgets are listed
        in Table~\ref{tab:experimental_iteration_budgets_memory}. At each code distance, failure counts and shot counts are pooled across all evaluated patches. Other details are the same as in Fig.~\ref{fig:accuracy_comparison_simulation_data}
    }
    \label{fig:accuracy_comparison_exp_data_memory_willow}
\end{figure}

\begin{figure}[!htb]
    \centering
    \includegraphics[width=1\linewidth]{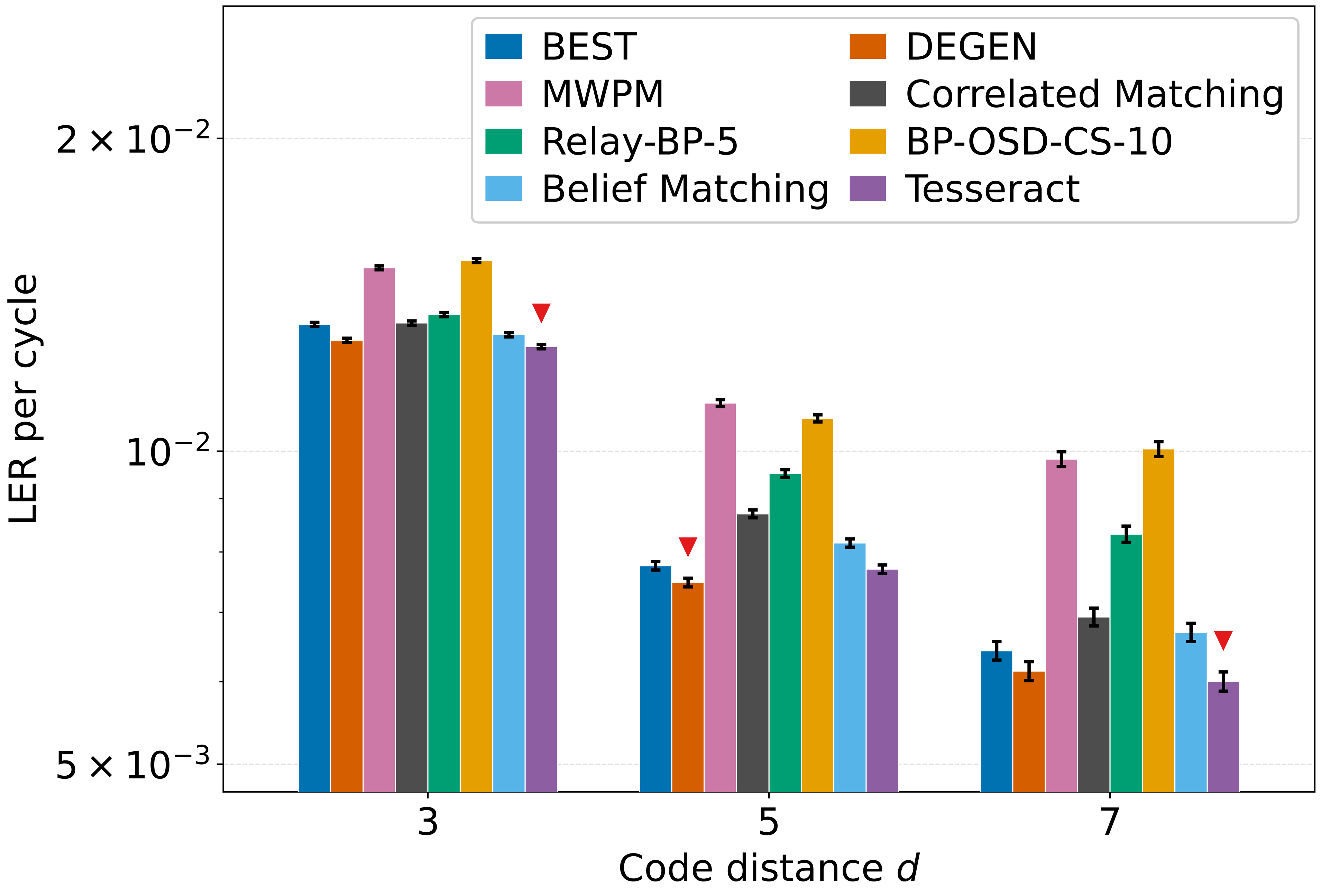}
    \caption{
        Comparison of decoding accuracy on experimental surface-code
        memory datasets from the Zuchongzhi~3.2 processor at code
        distances $d=3,5,7$.
        Other details are the same as in Fig.~\ref{fig:accuracy_comparison_exp_data_memory_willow}
    }
    \label{fig:accuracy_comparison_exp_data_memory_zuchongzhi}
\end{figure}

Fig.~\ref{fig:accuracy_comparison_exp_data_memory_willow} and Fig.~\ref{fig:accuracy_comparison_exp_data_memory_zuchongzhi} show the results for the Willow and Zuchongzhi~3.2 memory datasets, respectively. In both datasets, DEGEN yields lower observed LERs than BEST, Relay-BP, BP-OSD, and the matching-based decoders across the plotted distances, while remaining close to Tesseract.

\begin{figure*}[!t]
    \centering
    \includegraphics[width=0.8\linewidth]{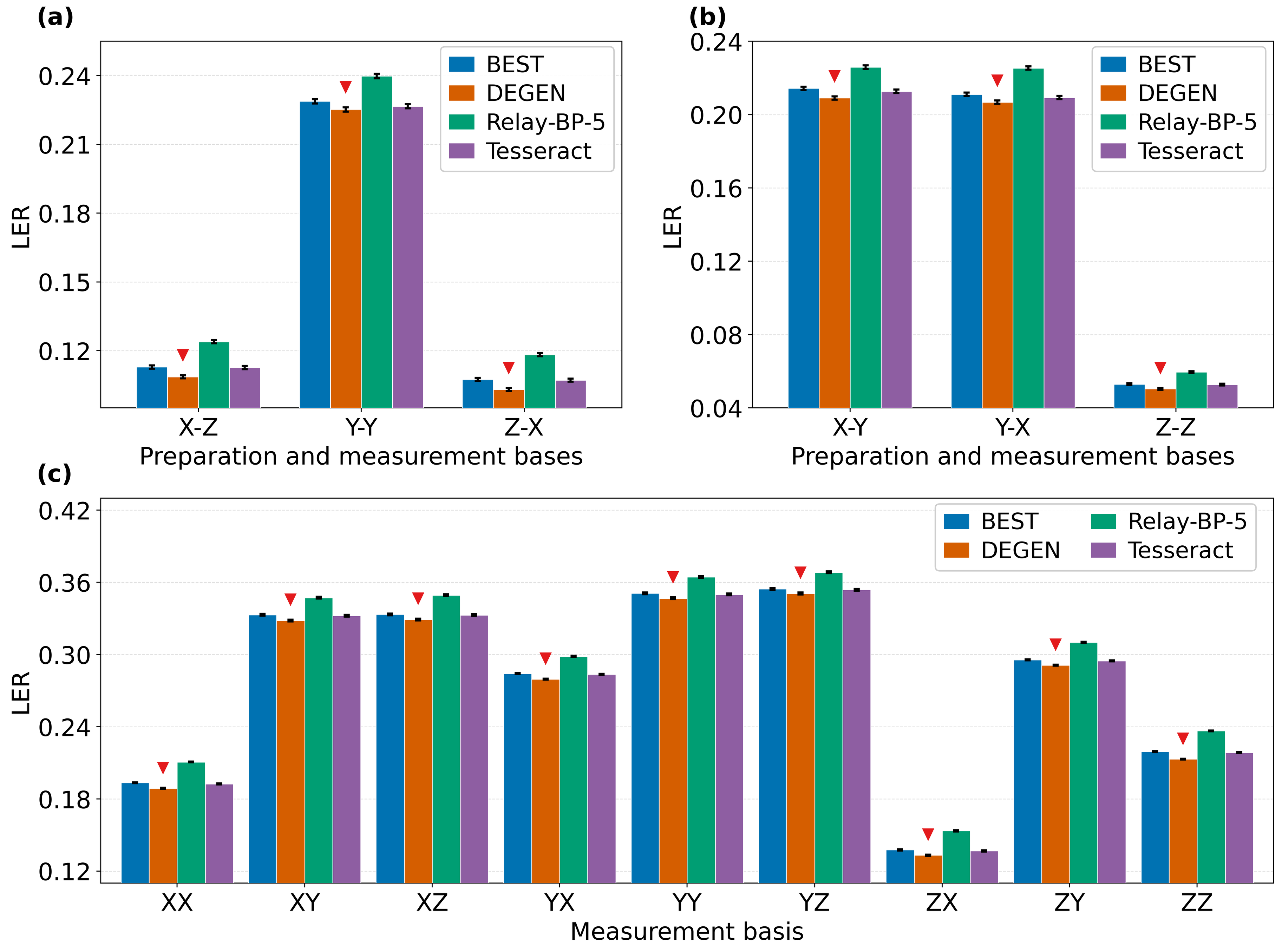}
    \caption{Comparison of decoding accuracy on experimental logical $H$, $S$, and CNOT operation datasets from the Zuchongzhi~3.2 processor using distance-3 surface codes. Bars show the LER for the complete logical-operation experiment in each basis configuration, without normalization by the number of QEC cycles. Red inverted triangles mark the bars with the lowest LER in each group. Error bars indicate $1\sigma$ statistical uncertainties. Comp-BP is evaluated in BEST and DEGEN modes with $K=1000$. The patch- and basis-dependent iteration budgets are listed in Table~\ref{tab:experimental_iteration_budgets_LO}. (a) Logical $H$. (b) Logical $S$. (c) Logical CNOT.}
    \label{fig:accuracy_comparison_exp_data_logical_operation}
\end{figure*}

Fig.~\ref{fig:accuracy_comparison_exp_data_logical_operation} extends the comparison to logical $H$, $S$, and CNOT operations on distance-3 surface codes on Zuchongzhi~3.2. Across all tested basis configurations, DEGEN achieves lower observed LERs than BEST, Relay-BP-5 and Tesseract. These results demonstrate that the accuracy benefits of Comp-BP extend beyond quantum memory to logical operations.

\section{Estimation of decoding latency}
\label{sec:estimation_latency}

We estimate the processing time of the BP iteration stage, the SM, and the DU under a fully parallel reference hardware model. The SM begins processing a candidate after its corresponding IM stops, and the DU performs global selection after all candidate scores and logical-class labels are available. These estimates describe the computational stages considered here and do not constitute rigorous end-to-end latency bounds. Syndrome distribution, communication, and routing delays require a dedicated hardware implementation to quantify.

Let $\xi=(c,d,r,K)$ denote a benchmark configuration, where $c$ specifies the code, $d$ is the code distance, $r$ is the number of QEC cycles, and $K$ is the ensemble size. The cumulative iteration budget $T_{\max}(c,d,r)$ is taken from the corresponding benchmark configuration.

For a budget-based reference estimate, we take the BP stage to execute its full permitted iteration depth, $T_{\max}(c,d,r)$. This bounds the BP iteration count even when early-break is enabled. With all $K$ instances operating concurrently, the estimated block processing time in mode $m\in\{\mathrm{BEST},\mathrm{DEGEN}\}$ is
\begin{equation}
\begin{split}
    L_m^{\mathrm{est}}(\xi)
    &=
    \tau_{\mathrm{it}}T_{\max}(c,d,r)
    +L_{\mathrm{SM}}(\xi)\\
    &\quad+
    L_{\mathrm{DU},m}(\xi),
\end{split}
    \label{eq:latency_general}
\end{equation}
where $\tau_{\mathrm{it}}$ is the reference time per BP iteration, $L_{\mathrm{SM}}$ is the fixed candidate-scoring latency, and $L_{\mathrm{DU},m}$ is the mode-dependent DU latency. The SM estimate also accommodates the logical-label computation performed concurrently with scoring, as specified below.

Following the iteration-based timing analysis of Relay-BP~\cite{maurer2025real}, we use $\tau_{\mathrm{it}}=24\,\mathrm{ns}$ as a reference based on its gross-code FPGA implementation. For the SM and DU, we assume a clock period of $\tau_{\mathrm{clk}}=4\,\mathrm{ns}$. These timing parameters are reference assumptions rather than measured timings of Comp-BP.

\textbf{Scoring module.}
As described in Sec.~\ref{sec:scoring_module}, both decoding modes obtain their scores from the weighted sum $W_k=\sum_{n=1}^{N}\hat{e}_{k,n}\lambda_n$. We assume that the original LLRs are stored locally and that the selected terms are summed using a fully parallel, balanced binary reduction tree. The reference pipeline allocates one cycle to input selection, $\lceil\log_2N\rceil$ cycles to summation, and two cycles to output formatting. In BEST mode, the affine transformation $\mathcal{S}(\hat{\bm{e}}_k)=(A-2W_k)/D$ is evaluated using precomputed coefficients, with one reference cycle for multiplication and one for addition. In DEGEN mode, the output stage produces $\ell_k=-W_k$ and is padded to the same fixed latency. Thus, the reference SM pipeline depth is
\begin{equation}
    C_{\mathrm{SM}}(N)
    =
    1+\lceil\log_2N\rceil+2.
    \label{eq:sm_pipeline_depth}
\end{equation}

For a common reference pipeline, we choose a capacity of $N_{\mathrm{ref}}=10^6$ error mechanisms. The largest merged DEM in our benchmarks is that of the two-gross code, which contains $N=206\,352$ error mechanisms. The reference capacity substantially exceeds the largest merged DEM in our benchmarks. We use this enlarged capacity to obtain a conservative reference estimate of the reduction-tree depth.

The resulting reference SM pipeline depth and latency are
\begin{equation}
\begin{aligned}
    C_{\mathrm{SM}}^{\mathrm{ref}}
    &= 1+\left\lceil\log_2N_{\mathrm{ref}}\right\rceil+2\\
    &= 1+20+2=23,
\end{aligned}
    \label{eq:sm_pipeline_assumption}
\end{equation}
and
\begin{equation}
    L_{\mathrm{SM}}^{\mathrm{ref}}
    =
    \tau_{\mathrm{clk}}C_{\mathrm{SM}}^{\mathrm{ref}}
    =
    92\,\mathrm{ns}.
    \label{eq:sm_latency_reference}
\end{equation}
We use $L_{\mathrm{SM}}(\xi)=L_{\mathrm{SM}}^{\mathrm{ref}}$ for all configurations listed below.

The logical-class label $\mathcal{L}_k=O\hat{\bm{e}}_k$ is computed concurrently using parallel masked XOR reductions. We assume that all tracked logical labels are available within the same 23-cycle candidate-processing pipeline, so their computation does not add a separate serial stage. 

\textbf{BEST mode.}
The DU selects the highest-scoring converged candidate.
A binary comparison tree incorporating the convergence
flags has $\lceil\log_2 K\rceil$ levels.
Assuming one clock cycle per level, the DU pipeline
depth is
\begin{equation}
    C_{\mathrm{BEST}}(K)
    =
    \lceil\log_2 K\rceil,
\end{equation}
and its latency is
\begin{equation}
    L_{\mathrm{DU,BEST}}(\xi)
    =
    \tau_{\mathrm{clk}}C_{\mathrm{BEST}}(K).
\end{equation}
The estimated block processing time is therefore
\begin{equation}
\begin{split}
    L_{\mathrm{BEST}}^{\mathrm{est}}(\xi)
    &=
    \tau_{\mathrm{it}}T_{\max}(c,d,r)\\
    &\quad+
    \tau_{\mathrm{clk}}
    \left[
        C_{\mathrm{SM}}^{\mathrm{ref}}
        +C_{\mathrm{BEST}}(K)
    \right].
\end{split}
    \label{eq:latency_best}
\end{equation}
For $K=1000$, the largest ensemble size used in our
benchmarks, $C_{\mathrm{BEST}}(1000)=10$,
giving a DU latency of $40\,\mathrm{ns}$.

\textbf{DEGEN mode.}
The DU removes duplicate error vectors, aggregates the probabilities of distinct candidate solutions within each logical equivalence class, and selects the class with the largest aggregate probability. A reference implementation uses fully parallel comparisons and a fixed pipeline for class-wise aggregation and selection.

Let $C_{\mathrm{DEGEN}}(\xi)$ denote the DU pipeline depth, including deduplication, logical-class grouping, LogSumExp computation, and final class selection. Then
\begin{equation}
    L_{\mathrm{DU,DEGEN}}(\xi)
    =
    \tau_{\mathrm{clk}}C_{\mathrm{DEGEN}}(\xi),
\end{equation}
and the estimated block processing time is
\begin{equation}
\begin{split}
    L_{\mathrm{DEGEN}}^{\mathrm{est}}(\xi)
    &=
    \tau_{\mathrm{it}}T_{\max}(c,d,r)\\
    &\quad+
    \tau_{\mathrm{clk}}
    \left[
        C_{\mathrm{SM}}^{\mathrm{ref}}
        +C_{\mathrm{DEGEN}}(\xi)
    \right].
\end{split}
    \label{eq:latency_degen}
\end{equation}

We assume fully parallel comparisons and one clock cycle per binary reduction level. For $K=1000$, deduplication requires one cycle for bitwise equality tests, $\lceil\log_2N_{\mathrm{ref}}\rceil=20$ cycles for full-vector equality reduction, $\lceil\log_2K\rceil=10$ cycles for duplicate detection, and one cycle for masking. Thus,
\begin{equation}
    C_{\mathrm{dedup}}
    =
    1+20+10+1
    =
    32.
\end{equation}

For stable LogSumExp evaluation, maximum and sum reductions each require ten cycles. Assuming one cycle each for subtraction, exponential lookup, logarithm lookup, and final addition gives
\begin{equation}
    C_{\mathrm{lse}}
    =
    10+1+1+10+1+1
    =
    24.
\end{equation}
The sum-reduction tree is already included in this count.

Assuming that logical-class membership masks are computed in parallel with deduplication, and allocating ten additional cycles for final class selection, the reference DU pipeline depth is
\begin{equation}
    C_{\mathrm{DEGEN}}
    =
    32+24+10
    =
    66.
    \label{eq:degen_pipeline_assumption}
\end{equation}
At $\tau_{\mathrm{clk}}=4\,\mathrm{ns}$, this gives a DU latency of $264\,\mathrm{ns}$. Including the SM, the reference post-processing latencies are $132\,\mathrm{ns}$ for BEST and $356\,\mathrm{ns}$ for DEGEN.

For either mode, the amortized processing time per QEC cycle is
\begin{equation}
    \overline{L}_m^{\mathrm{est}}(\xi)
    =
    \frac{L_m^{\mathrm{est}}(\xi)}{r}.
    \label{eq:latency_per_cycle}
\end{equation}
For sequential processing of blocks containing $r$ new
cycles, the corresponding processing rate is
$r/L_m^{\mathrm{est}}(\xi)$. The estimated processing
rate keeps pace with syndrome generation when
\begin{equation}
    \overline{L}_m^{\mathrm{est}}(\xi)
    <
    \tau_{\mathrm{QEC}},
    \label{eq:latency_realtime}
\end{equation}
where $\tau_{\mathrm{QEC}}=1\,\mu\mathrm{s}$ is used as the reference QEC cycle time. This condition concerns processing throughput under the assumed block-processing model. The amortized quantity $\overline{L}_m^{\mathrm{est}}$ does not represent the latency of an individual logical decision. Meeting a logical-operation feedforward deadline requires a separate assessment of the delay from the availability of the last relevant measurement to the availability of the required logical decision.

Table~\ref{tab:latency_summary} summarizes the reference estimates. For row $i$, define $t_i=T_{\max}(c_i,d_i,r_i)$. All rows use $K=1000$, the common SM latency $L_{\mathrm{SM}}^{\mathrm{ref}}=92\,\mathrm{ns}$, and DU latencies of $40\,\mathrm{ns}$ for BEST and $264\,\mathrm{ns}$ for DEGEN. The estimated block processing times are
\begin{equation}
\begin{aligned}
    B_i
    &=
    \left(24t_i+132\right)\,\mathrm{ns},\\
    D_i
    &=
    \left(24t_i+356\right)\,\mathrm{ns}.
\end{aligned}
    \label{eq:latency_table_values}
\end{equation}
Their corresponding per-cycle estimates are $B_i/r_i$ and $D_i/r_i$.

\begin{table*}[!t]
    \centering
    \caption{Estimated block processing time and amortized processing time per QEC cycle, including the BP iteration stage, SM, and DU. The estimates use $\tau_{\mathrm{it}}=24\,\mathrm{ns}$, $\tau_{\mathrm{clk}}=4\,\mathrm{ns}$, and $N_{\mathrm{ref}}=10^6$. All rows use $K=1000$ and the common SM latency $L_{\mathrm{SM}}=92\,\mathrm{ns}$. The DU latencies are $40\,\mathrm{ns}$ for BEST and $264\,\mathrm{ns}$ for DEGEN. All timing columns are in ns. Per-cycle values are rounded to two decimal places.}
    \label{tab:latency_summary}
    \begin{ruledtabular}
        \begin{tabular}{lcccccccc}
            Code
            & $d$
            & $r$
            & $T_{\max}$
            & $K$
            & $L_{\mathrm{BEST}}^{\mathrm{est}}$
            & $\overline{L}_{\mathrm{BEST}}^{\mathrm{est}}$
            & $L_{\mathrm{DEGEN}}^{\mathrm{est}}$
            & $\overline{L}_{\mathrm{DEGEN}}^{\mathrm{est}}$ \\
            \hline
            Surface code & 3 & 7 & 15 & 1000
                & 492 & 70.29 & 716 & 102.29 \\
            Surface code & 7 & 7 & 45 & 1000
                & 1212 & 173.14 & 1436 & 205.14 \\
            Surface code & 11 & 7 & 90 & 1000
                & 2292 & 327.43 & 2516 & 359.43 \\
            Surface code & 15 & 7 & 120 & 1000
                & 3012 & 430.29 & 3236 & 462.29 \\
            Surface code & 19 & 7 & 165 & 1000
                & 4092 & 584.57 & 4316 & 616.57 \\
            Surface code & 23 & 7 & 225 & 1000
                & 5532 & 790.29 & 5756 & 822.29 \\
            Surface code & 11 & 11 & 120 & 1000
                & 3012 & 273.82 & 3236 & 294.18 \\
            Surface code & 7 & 11 & 75 & 1000
                & 1932 & 175.64 & 2156 & 196.00 \\
            Surface code & 7 & 35 & 150 & 1000
                & 3732 & 106.63 & 3956 & 113.03 \\
            Surface code & 7 & 59 & 240 & 1000
                & 5892 & 99.86 & 6116 & 103.66 \\
            Surface code & 7 & 83 & 315 & 1000
                & 7692 & 92.67 & 7916 & 95.37 \\
            \hline
            Color code & 7 & 7 & 195 & 1000
                & 4812 & 687.43 & 5036 & 719.43 \\
            \hline
            Gross code & 12 & 12 & 285 & 1000
                & 6972 & 581.00 & 7196 & 599.67 \\
            \hline
            Two-gross code & 18 & 18 & 495 & 1000
                & 12012 & 667.33 & 12236 & 679.78 \\
        \end{tabular}
    \end{ruledtabular}
\end{table*}

The processing-rate condition is checked separately for each configuration listed in Table~\ref{tab:latency_summary}:
\begin{equation}
    \frac{B_i}{r_i}<1000\,\mathrm{ns},
    \qquad
    \frac{D_i}{r_i}<1000\,\mathrm{ns}.
    \label{eq:latency_configuration_check}
\end{equation}
All listed configurations satisfy this reference processing-rate condition. The largest estimated amortized processing time is $822.29\,\mathrm{ns}$ per QEC cycle, obtained in DEGEN mode for the surface code with $d=23$ and $r=7$.

As shown in Fig.~\ref{fig:iter_with_r}, the selected iteration
budget $T_{\max}$ for the $d=7$ surface code grows approximately
linearly, or possibly sublinearly, with $r$ over the tested
range $r\le90$. The corresponding per-cycle estimates in
Table~\ref{tab:latency_summary}, for $d=7$ and
$r\in\{11,35,59,83\}$, decrease with $r$ in both BEST
and DEGEN modes.

For a fixed code, distance, and ensemble size, using the same reference SM and DU pipelines across the considered cycle counts gives
\[
    \overline{L}_m^{\mathrm{est}}(c,d,r,K)
    =
    \tau_{\mathrm{it}}\frac{T_{\max}(c,d,r)}{r}
    +
    \frac{L_{\mathrm{SM}}^{\mathrm{ref}}+L_{\mathrm{DU},m}}{r}.
\]
Under this common-pipeline assumption, the SM and DU contributions decrease as $1/r$. The BP contribution remains constant when $T_{\max}$ is proportional to $r$ and decreases when $T_{\max}/r$ decreases.

Let $r_0$ denote a reference cycle count. If
\begin{equation}
    \frac{T_{\max}(c,d,r)}{r}
    \le
    \frac{T_{\max}(c,d,r_0)}{r_0},
    \qquad r\ge r_0,
\end{equation}
then
\begin{equation}
    \overline{L}_m^{\mathrm{est}}(c,d,r,K)
    \le
    \overline{L}_m^{\mathrm{est}}(c,d,r_0,K).
\end{equation}
Consequently, satisfying the reference processing-rate condition at $r_0$ is sufficient for all larger cycle counts within the considered range for which $T_{\max}(c,d,r)/r\le T_{\max}(c,d,r_0)/r_0$ holds under the common-pipeline assumption.

With early-break enabled, the BP completion time for a shot is determined by the slowest instance. Let $t_k\le T_{\max}(c,d,r)$ denote the cumulative iteration count of instance $k$. Since all SMs have the same fixed latency and operate independently after their respective IMs stop, the DU input becomes ready after $\tau_{\mathrm{it}}\max_k t_k+L_{\mathrm{SM}}^{\mathrm{ref}}$. The corresponding block processing time is
\begin{equation}
\begin{split}
    L_{m,\mathrm{on}}^{\mathrm{est}}(\xi)
    &=
    \tau_{\mathrm{it}}\max_{1\le k\le K}t_k\\
    &\quad+
    L_{\mathrm{SM}}^{\mathrm{ref}}
    +L_{\mathrm{DU},m}(\xi).
\end{split}
    \label{eq:latency_early_break}
\end{equation}
Early-break reduces the block processing time only when all instances finish before exhausting their iteration budgets.

\begin{figure}[!htb]
    \centering
    \includegraphics[width=0.9\linewidth]{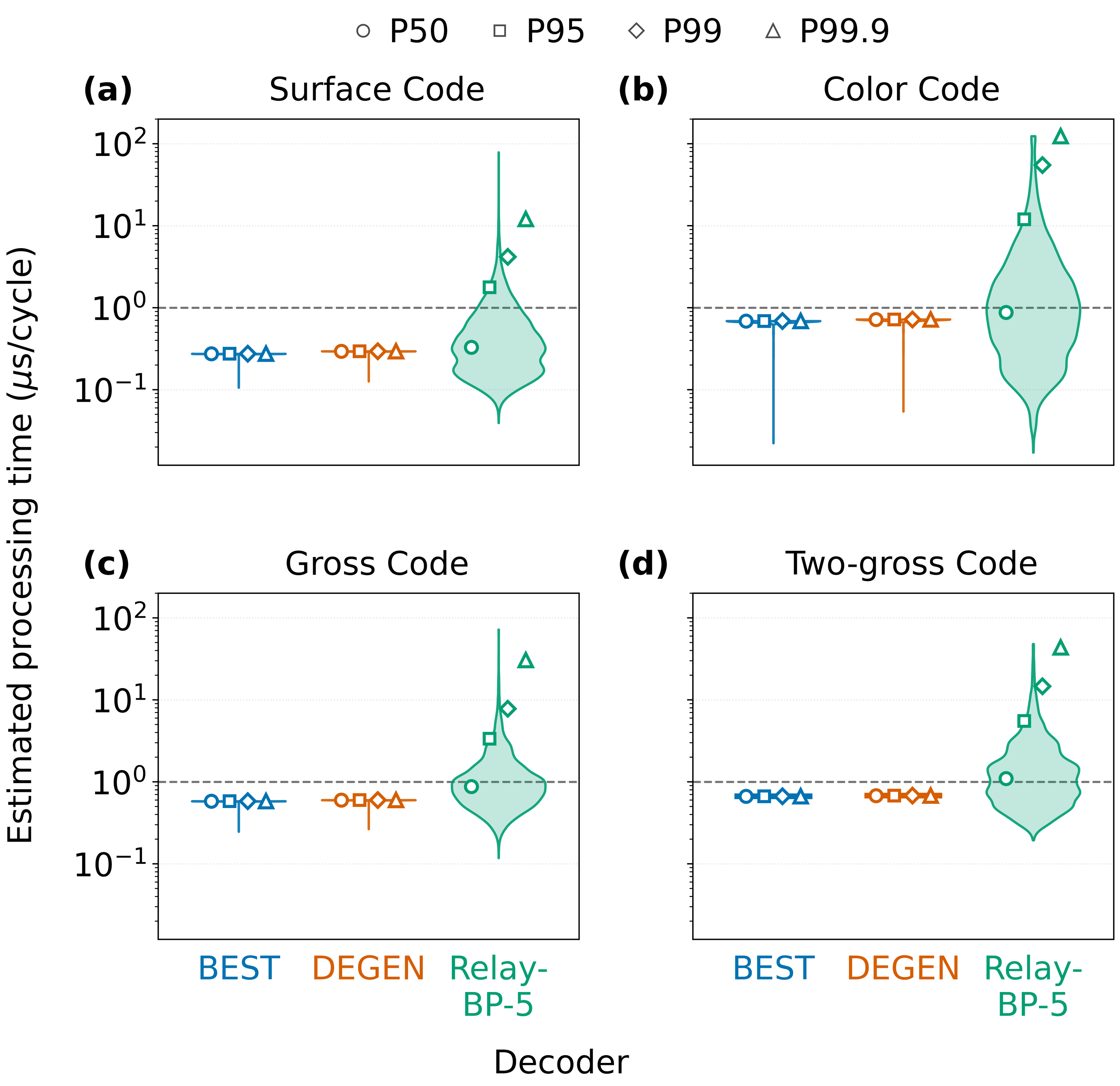}
    \caption{Violin plots of the estimated processing times per QEC cycle for Comp-BP (BEST and DEGEN) and Relay-BP-5 on the (a) surface ($d=r=11$), (b) color ($d=r=7$), (c) gross ($d=r=12$), and (d) two-gross ($d=r=18$) codes. Each decoder is evaluated on $2\times10^4$ shots per configuration, including shots that exhaust the iteration budget. Comp-BP uses $K=1000$ instances with early-break enabled. Timing estimates assume $\tau_{\mathrm{it}}=24 \mathrm{ns}$. Comp-BP additionally includes per-shot SM and DU latencies of $92 \mathrm{ns}$ and $40 \mathrm{ns}$ (BEST) or $264 \mathrm{ns}$ (DEGEN), amortized over $r$ cycles; the Relay-BP-5 timing estimate accounts only for the time spent in the iterative decoding process. Violin widths represent kernel density estimates in log-transformed time, independently scaled to equal maximum width. P50, P95, P99, and P99.9 denote the empirical 50th, 95th, 99th, and 99.9th percentiles, respectively, with their markers horizontally offset to distinguish coincident values. Constant-valued distributions appear as horizontal segments. The dashed line marks $1,\mu\mathrm{s}$ per QEC cycle.}
    \label{fig:decoding_latency_jitter_comparison}
\end{figure}

\textbf{Comparison of processing time and jitter.} We evaluate Comp-BP and Relay-BP-5 on the same $N_{\mathrm{shots}}=2\times10^4$ shots for each benchmark configuration and compare their estimated amortized processing times per QEC cycle and shot-to-shot fluctuations under the reference timing model. Comp-BP uses early-break, while Relay-BP-5 follows its specified relay stopping rules. All shots are included in the statistics, including those that exhaust the available iteration budget.

For shot $j$, the effective BP iteration count of Comp-BP is determined by its slowest instance, whereas that of Relay-BP is the sum over its sequentially executed BP stages:
\begin{equation}
\begin{aligned}
    T_{\mathrm{Comp},j}
    &= \max_{1\le k\le K} t^{\mathrm{Comp}}_{j,k}, \\
    T_{\mathrm{Relay},j}
    &= \sum_{\ell=1}^{R_j} t^{\mathrm{Relay}}_{j,\ell}.
\end{aligned}
\end{equation}
Here, $t^{\mathrm{Comp}}_{j,k}$ is the cumulative iteration count of instance $k$ across all monitor--switch attempts for shot $j$, and $R_j$ is the number of BP stages (referred to as ``legs'' in Ref.~\cite{muller2025improved}) actually executed by Relay-BP for that shot, including its initial leg. Iterations spent in unconverged instances or legs are also included.

Using the reference timing model, we estimate the block processing time and its amortized value per QEC cycle as
\begin{equation}
\begin{aligned}
    L_{D,j}^{\mathrm{est}}(\xi)
    &=
    \tau_{\mathrm{it}}T_{D,j}
    +L_{\mathrm{SM},D,j}(\xi)\\
    &\quad+
    L_{\mathrm{DU},D,j}(\xi),\\
    \overline{L}_{D,j}^{\mathrm{est}}(\xi)
    &=
    \frac{L_{D,j}^{\mathrm{est}}(\xi)}{r},
\end{aligned}
    \label{eq:latency_shot_comparison}
\end{equation}
where $D\in\{\mathrm{Comp\text{-}BEST},\mathrm{Comp\text{-}DEGEN},\mathrm{Relay}\}$ and $T_{D,j}=T_{\mathrm{Comp},j}$ for both Comp-BP modes. For Comp-BP, $L_{\mathrm{SM},D,j}=92\,\mathrm{ns}$ for every shot, while $L_{\mathrm{DU},D,j}=40\,\mathrm{ns}$ in BEST mode and $264\,\mathrm{ns}$ in DEGEN mode. For Relay-BP-5, we retain a BP-only reference estimate by neglecting additional scoring and selection costs and setting $L_{\mathrm{SM},\mathrm{Relay},j}=L_{\mathrm{DU},\mathrm{Relay},j}=0$. Relay-BP therefore receives no additional overhead penalty in this comparison.

We calculate the sample mean and sample standard deviation of the estimated amortized processing times per QEC cycle:
\begin{equation}
\begin{aligned}
    \mu_D
    &= \frac{1}{N_{\mathrm{shots}}}
       \sum_{j=1}^{N_{\mathrm{shots}}}
       \overline{L}_{D,j}^{\mathrm{est}}(\xi), \\
    \sigma_D
    &= \sqrt{\frac{1}{N_{\mathrm{shots}}-1}
       \sum_{j=1}^{N_{\mathrm{shots}}}
       \left(
           \overline{L}_{D,j}^{\mathrm{est}}(\xi)-\mu_D
       \right)^2}.
\end{aligned}
\end{equation}

For Comp-BP, the fixed SM and DU latencies shift the mean amortized processing time by $(L_{\mathrm{SM}}^{\mathrm{ref}}+L_{\mathrm{DU},m})/r$ without changing its standard deviation. Consequently, BEST and DEGEN have identical standard deviations for the same BP iteration statistics, although their mean processing times differ.

Fig.~\ref{fig:decoding_latency_jitter_comparison} presents the per-shot estimated latency distributions of Comp-BP and Relay-BP-5 on the same decoding tasks. Table~\ref{tab:decoding_latency_jitter_comparison} summarizes the standard deviations and their relative reductions compared with Relay-BP. Under the tested configurations and reference timing model, the comparison shows that Comp-BP achieves lower mean estimated amortized processing times per QEC cycle and substantially smaller shot-to-shot fluctuations than Relay-BP-5 across all four benchmarks.

\begin{table}[!htb]
    \centering
    \caption{Standard deviations of the estimated amortized processing times per QEC cycle and reductions relative to Relay-BP-5, using $2\times10^4$ shots, $\tau_{\mathrm{it}}=24\,\mathrm{ns}$, and $K=1000$ for Comp-BP. Comp-BP includes a fixed SM latency of $92\,\mathrm{ns}$ and fixed DU latencies of $40\,\mathrm{ns}$ for BEST and $264\,\mathrm{ns}$ for DEGEN. These fixed contributions do not affect the standard deviations, so BEST and DEGEN share the Comp-BP column. Additional scoring and selection costs are neglected for Relay-BP-5. Reduction is $(1-\sigma_{\mathrm{Comp}}/\sigma_{\mathrm{Relay}})\times100\%$. The zero entry corresponds to every Comp-BP shot having a BP-stage completion time of $T_{\max}=495$ iterations.}
    \label{tab:decoding_latency_jitter_comparison}
    \begin{ruledtabular}
        \setlength{\tabcolsep}{3pt}
        \renewcommand{\arraystretch}{1.12}
        \begin{tabular}{@{}lrrr@{}}
            Code
            & \multicolumn{1}{c}{\shortstack{Comp-BP\\(BEST/DEGEN)}}
            & \multicolumn{1}{c}{Relay-BP-5}
            & \multicolumn{1}{c}{Reduction} \\
            & \multicolumn{1}{c}{$\sigma_{\mathrm{Comp}}$ (ns)}
            & \multicolumn{1}{c}{$\sigma_{\mathrm{Relay}}$ (ns)}
            & \multicolumn{1}{c}{(\%)} \\[1pt]
            \hline
            \shortstack[l]{Surface code\\($d=r=11$)}
                & 11.32 & 1258.55  & 99.10  \\
            \shortstack[l]{Color code\\($d=r=7$)}
                & 76.72 & 11081.92 & 99.31  \\
            \shortstack[l]{Gross code\\($d=r=12$)}
                & 18.03 & 2368.16  & 99.24  \\
            \shortstack[l]{Two-gross code\\($d=r=18$)}
                & 0.00  & 3159.70  & 100.00 \\
        \end{tabular}
    \end{ruledtabular}
\end{table}

\section{Conclusion}
\label{sec:conclusion}

We have introduced Comp-BP, a parallel belief-propagation decoder that uses computational width to improve decoding accuracy under a bounded BP iteration budget. Independent EWAInit-BP instances explore different decoding trajectories from the original priors, allowing the candidate search to expand without introducing dependencies between instances. With sufficient parallel hardware and a fixed per-instance iteration budget, increasing the ensemble size does not increase the maximum BP iteration depth. These results support a shift from an accuracy--latency trade-off toward an accuracy--hardware trade-off under a bounded BP iteration budget.

The effectiveness of this approach depends on both generating useful candidates and exploiting their logical equivalence. Monitor--switch improves the probability of obtaining syndrome-consistent candidates, while DEGEN selection uses the probability mass of distinct discovered candidates within each logical equivalence class. Together, these mechanisms improve the accuracy attainable with a given ensemble size. The benchmarks on surface code and color code show decreasing LERs as the ensemble grows, with no clear saturation over the tested range, and demonstrate accuracy beyond the tested Relay-BP-5 baseline. Simulation benchmarks on surface, color, gross, and two-gross codes show that, in the tested configurations, DEGEN reduces the LER per QEC cycle relative to Relay-BP-5 by approximately $29\%$ for both the surface code ($d=r=11$) and the color code ($d=r=7$), $55\%$ for the gross code ($d=r=12$), and $46\%$ for the two-gross code ($d=r=18$). This advantage extends to experimental surface-code memory datasets from both Zuchongzhi~3.2 and Willow, where DEGEN achieves lower observed LERs per QEC cycle than Relay-BP and BP-OSD across the plotted code distances, while remaining close to Tesseract. On the distance-3 logical $H$, $S$, and CNOT datasets from Zuchongzhi~3.2, DEGEN provides a lower LER than Relay-BP-5 and Tesseract across the tested basis configurations.

Using the gross-code FPGA implementation of Relay-BP as a timing reference, we estimate the BP-stage processing time from a reference iteration time of $24\,\mathrm{ns}$ and the benchmark-specific iteration budgets. With a common reference capacity of $N_{\mathrm{ref}}=10^6$ and an assumed $4\,\mathrm{ns}$ clock period, we also include a fixed SM latency of $92\,\mathrm{ns}$ and DU latencies of $40\,\mathrm{ns}$ for BEST and $264\,\mathrm{ns}$ for DEGEN. These combined reference estimates remain below $1\,\mu\mathrm{s}$ per QEC cycle for all configurations listed in Table~\ref{tab:latency_summary}. Under the same reference timing model, the shot-based comparison indicates lower mean estimated processing times and substantially smaller shot-to-shot fluctuations than Relay-BP-5 in the four tested benchmark configurations. These estimates support the real-time potential of Comp-BP, while a dedicated hardware implementation remains necessary to establish end-to-end latency and quantify the associated area, power, and communication costs.

This work focuses on the algorithmic trade-off between decoding
accuracy and computational width. With a fixed per-instance
iteration budget, increasing the ensemble size can improve decoding
accuracy while keeping the maximum BP iteration depth unchanged.
At large \(K\), however, fully parallel execution places substantial
demands on classical processing, storage, and interconnect resources. We leave the design of dedicated hardware for Comp-BP to future work.
A practical hardware implementation may therefore benefit from
adapting parts of Comp-BP to the available resources. For example,
in DEGEN mode, the reduced log-likelihood already computed by the
SM could serve as a deterministic key for deduplication.
Full-vector comparisons would then be needed only among candidates
with the same key. This preserves exact deduplication while
potentially reducing the number of full-vector comparisons. The
resulting resource and latency trade-offs remain to be quantified in
a hardware implementation.

\begin{acknowledgments}
This research was supported by the Quantum Science and Technology–National  Science and Technology Major Project (2021ZD0300200).
\end{acknowledgments}


\appendix

\section{Bayesian Optimization for memory factors}
\label{app:bo}

This appendix describes the Bayesian optimization (BO) procedure
for selecting the memory-factor sampling intervals of Comp-BP.

\subsection{Optimization objective}
\label{sec:problem}

We parameterize the memory-factor sampling interval by its center $c$ and width $w$, with $\theta=(c,w)$. For each attempt, the memory factors are sampled independently according to
\begin{equation}
    \alpha_{k,n}^{(a)}
    \sim
    \mathcal{U}\!\left(c-\frac{w}{2},\,c+\frac{w}{2}\right),
\end{equation}
and remain fixed throughout that attempt, as described in
Sec.~\ref{sec:iteration_module}. The search includes intervals containing negative factors for comparison. The intervals ultimately adopted for Comp-BP contain no negative factors.

Each evaluation of $\theta$ produces a finite-sample estimate
$\widehat{\mathrm{LER}}(\theta)$ using the full ensemble of
$K$ decoding instances. The code, noise model, iteration
settings, early-break setting, and decision mode are held
fixed during each search. The objective is
\begin{equation}
    \theta^\star
    \in
    \underset{\theta\in\Theta_{\mathrm{grid}}}{\arg\min}
    f(\theta),
    \qquad
    f(\theta)
    =
    \mathbb{E}\!\left[
        \widehat{\mathrm{LER}}(\theta)
    \right].
    \label{eq:problem}
\end{equation}
The expectation accounts for error sampling and random
memory factors. Thus, $f$ is a deterministic objective,
while its finite-sample observations are stochastic.

We use a finite search grid
$\Theta_{\mathrm{grid}}=\mathcal{C}\times\mathcal{W}$,
containing $21$ centers and $20$ widths, for a total of
$420$ candidate intervals. Parameter tuning uses $K=40$
instances per ensemble evaluation.

\subsection{Discrete Bayesian optimization}
\label{sec:dbo}

BO uses a probabilistic surrogate to select informative
evaluations of an expensive objective
\cite{mockus1978,jones1998}. In our setting, the search
space is the finite grid $\Theta_{\mathrm{grid}}$ of $420$
candidate intervals defined in Sec.~\ref{sec:problem}, and
the search is confined to this grid: both the initial design
and the subsequent adaptive proposals are restricted to grid
points. Denote the grid points by $\theta_{ij}=(c_j,w_i)$,
indexed by $(i,j)\in\{1,\dots,20\}\times\{1,\dots,21\}$; the task is
then to identify $\arg\min_{(i,j)} f(\theta_{ij})$ under an
evaluation budget much smaller than the $420$ candidates. We
normalize the interval coordinates to $[0,1]^2$
and standardize the observed LERs before fitting a Gaussian
process (GP). The GP uses a
squared-exponential covariance
\begin{equation}
    k(x,x')
    =
    \sigma_f^2
    \exp\!\left(
        -\frac{\|x-x'\|_2^2}{2h^2}
    \right),
\end{equation}
where $\sigma_f^2$ is the signal variance and $h$ is the
length scale. A diagonal regularization term of $10^{-10}$
is added to the covariance matrix for numerical stability.

Let $\mu_t(x)$ and $\sigma_t(x)$ denote the GP posterior
mean and standard deviation after $t$ evaluations, and let
$z_t^\star$ be the smallest standardized observation.
The expected improvement (EI) acquisition function is
\begin{equation}
\begin{split}
    \operatorname{EI}_t(x)
    &=
    \bigl(z_t^\star-\mu_t(x)\bigr)\Phi\!\bigl(u_t(x)\bigr)
    \\
    &\quad+
    \sigma_t(x)\phi\!\bigl(u_t(x)\bigr),
\end{split}
\end{equation}
where
\begin{equation}
    u_t(x)
    =
    \frac{z_t^\star-\mu_t(x)}{\sigma_t(x)},
\end{equation}
and $\phi$ and $\Phi$ are the standard normal density and
distribution functions. When $\sigma_t(x)=0$, EI is evaluated
by its limit,
$\max\{z_t^\star-\mu_t(x),0\}$.

The initial design consists of a uniform $5\times5$ grid
spanning the parameter range. Because the search space is
$\Theta_{\mathrm{grid}}$, its points are projected to the
nearest candidate intervals and deduplicated, giving $25$
initial evaluations for the grid used here.

At each subsequent step, the candidate set consists of the
unevaluated grid points; EI is evaluated at every candidate,
and a maximizer is selected for evaluation.
The new observation is added to the dataset, and the GP
is refitted. If GP fitting fails, the next point is selected
uniformly from the unsampled candidates.

The search performs $25$ adaptive evaluations after
initialization, giving a total budget of $50$ evaluations,
approximately $12\%$ of the heatmap scan.

\section{Iteration budgets for decoding experimental data}
\label{app:experimental_iteration_budgets}

\onecolumngrid
\noindent\par
\begin{table}[H]
    \centering
    \caption{Iteration budgets for decoding experimental surface-code memory datasets from Willow and Zuchongzhi~3.2 at code distances $d=3,5,7$.}
    \label{tab:experimental_iteration_budgets_memory}
    \begin{ruledtabular}
        \begin{tabular}{llcccc}
            Quantum Processor
            & Code
            & Patch coordinates
            & Basis
            & $T_{\mathrm{monitor}}$
            & $T_{\max}$ \\
            \hline

            Willow & Surface Code ($d=3$) & $(2,7)$ & $Z$ & 10 & 30 \\

            Willow & Surface Code ($d=3$) & $(4,5)$ & $Z$ & 10 & 30 \\

            Willow & Surface Code ($d=3$) & $(4,9)$ & $Z$ & 10 & 30 \\

            Willow & Surface Code ($d=3$) & $(6,3)$ & $Z$ & 10 & 30 \\

            Willow & Surface Code ($d=3$) & $(6,7)$ & $Z$ & 10 & 30 \\
 
            Willow & Surface Code ($d=3$) & $(6,11)$ & $Z$ & 10 & 30 \\

            Willow & Surface Code ($d=3$) & $(8,5)$ & $Z$ & 10 & 30 \\

            Willow & Surface Code ($d=3$) & $(8,9)$ & $Z$ & 10 & 30 \\

            Willow & Surface Code ($d=3$) & $(10,7)$ & $Z$ & 10 & 30 \\

            Willow & Surface Code ($d=5$) & $(4,7)$ & $Z$ & 25 & 75 \\
  
            Willow & Surface Code ($d=5$) & $(6,5)$ & $Z$ & 25 & 75 \\

            Willow & Surface Code ($d=5$) & $(6,9)$ & $Z$ & 25 & 75 \\

            Willow & Surface Code ($d=5$) & $(8,7)$ & $Z$ & 25 & 75 \\

            Willow & Surface Code ($d=7$) & $(6,7)$ & $Z$ & 40 & 120 \\

            Zuchongzhi 3.2 & Surface Code ($d=3$) & $(0,0)$ & $Z$ & 10 & 30 \\

            Zuchongzhi 3.2 & Surface Code ($d=3$) & $(0,2)$ & $Z$ & 10 & 30 \\

            Zuchongzhi 3.2 & Surface Code ($d=3$) & $(0,4)$ & $Z$ & 10 & 30 \\

            Zuchongzhi 3.2 & Surface Code ($d=3$) & $(2,0)$ & $Z$ & 10 & 30 \\

            Zuchongzhi 3.2 & Surface Code ($d=3$) & $(2,2)$ & $Z$ & 10 & 30 \\

            Zuchongzhi 3.2 & Surface Code ($d=3$) & $(2,4)$ & $Z$ & 10 & 30 \\

            Zuchongzhi 3.2 & Surface Code ($d=3$) & $(4,0)$ & $Z$ & 10 & 30 \\

            Zuchongzhi 3.2 & Surface Code ($d=3$) & $(4,2)$ & $Z$ & 10 & 30 \\

            Zuchongzhi 3.2 & Surface Code ($d=3$) & $(4,4)$ & $Z$ & 10 & 30 \\

            Zuchongzhi 3.2 & Surface Code ($d=5$) & $(0,0)$ & $Z$ & 25 & 75 \\

            Zuchongzhi 3.2 & Surface Code ($d=5$) & $(0,2)$ & $Z$ & 25 & 75 \\

            Zuchongzhi 3.2 & Surface Code ($d=5$) & $(2,0)$ & $Z$ & 25 & 75 \\

            Zuchongzhi 3.2 & Surface Code ($d=5$) & $(2,2)$ & $Z$ & 25 & 75 \\

            Zuchongzhi 3.2 & Surface Code ($d=7$) & $(0,0)$ & $Z$ & 45 & 135 \\
        \end{tabular}
    \end{ruledtabular}
\end{table}

\begin{table}[H]
    \centering
    \caption{Iteration budgets for decoding experimental datasets of logical $H$, $S$, and CNOT operations on distance-$3$ surface codes on Zuchongzhi~3.2.}
    \label{tab:experimental_iteration_budgets_LO}
    \begin{ruledtabular}
        \begin{tabular}{llccc}
            Quantum Processor
            & Code
            & Basis
            & $T_{\mathrm{monitor}}$
            & $T_{\max}$ \\
            \hline
            Zuchongzhi 3.2 & Surface Code Logical H ($d=3$) &  $X\rightarrow Z$ & 15 & 45 \\
            Zuchongzhi 3.2 & Surface Code Logical H ($d=3$) &  $Y\rightarrow Y$ & 15 & 45 \\
            Zuchongzhi 3.2 & Surface Code Logical H ($d=3$) &  $Z\rightarrow X$ & 15 & 45 \\
            Zuchongzhi 3.2 & Surface Code Logical S ($d=3$) &  $X\rightarrow Y$ & 15 & 45 \\
            Zuchongzhi 3.2 & Surface Code Logical S ($d=3$) &  $Y\rightarrow X$ & 15 & 45 \\
            Zuchongzhi 3.2 & Surface Code Logical S ($d=3$) &  $Z\rightarrow Z$ & 10 & 30 \\
            Zuchongzhi 3.2 & Surface Code Logical CNOT ($d=3$) & $XX$ & 20 & 60 \\
            Zuchongzhi 3.2 & Surface Code Logical CNOT ($d=3$) &  $XY$ & 20 & 60 \\
            Zuchongzhi 3.2 & Surface Code Logical CNOT ($d=3$) &  $XZ$ & 20 & 60 \\
            Zuchongzhi 3.2 & Surface Code Logical CNOT ($d=3$) &  $YX$ & 20 & 60 \\
            Zuchongzhi 3.2 & Surface Code Logical CNOT ($d=3$) &  $YY$ & 20 & 60 \\
            Zuchongzhi 3.2 & Surface Code Logical CNOT ($d=3$) &  $YZ$ & 20 & 60 \\
            Zuchongzhi 3.2 & Surface Code Logical CNOT ($d=3$) &  $ZX$ & 20 & 60 \\
            Zuchongzhi 3.2 & Surface Code Logical CNOT ($d=3$) &  $ZY$ & 20 & 60 \\
            Zuchongzhi 3.2 & Surface Code Logical CNOT ($d=3$) & $ZZ$ & 20 & 60 \\
        \end{tabular}
    \end{ruledtabular}
\end{table}
\twocolumngrid

Tables~\ref{tab:experimental_iteration_budgets_memory} and ~\ref{tab:experimental_iteration_budgets_LO} list the monitor--switch intervals $T_{\mathrm{monitor}}$ and maximum iteration budgets $T_{\max}$ used for decoding each experimental dataset.

\section{Decoder settings}
\label{app:decoder_settings}

The decoder settings used in Sec.~\ref{sec:benchmarks} are shown in Table~\ref{tab:decoder_settings}.

\onecolumngrid
\noindent\par
\begin{table}[H]
    \centering
    \caption{Implementations and key parameters of the benchmark decoders.}
    \label{tab:decoder_settings}
    \begin{ruledtabular}
        \begin{tabular}{p{0.15\textwidth}p{0.23\textwidth}p{0.56\textwidth}}
            Decoder & Implementation & Key parameters \\
            \hline

            Relay-BP-5
            & \href{https://github.com/trmue/relay}{\texttt{trmue/relay}} 0.2.2
            & $S=5$, $R=600$; initial/subsequent iteration budgets: $80/60$; $\alpha=1$.
            Initial memory factor: $\gamma_0=0.35$ for surface/color codes and $0.125$ for gross/two-gross codes.
            Subsequent sampling intervals: surface $[-0.254,0.985]$; color $[-0.1001721,0.5980714]$; gross $[-0.24,0.66]$; two-gross $[-0.161,0.815]$.The interval for color is obtained using the gradient-free optimization as in \href{https://github.com/trmue/relay/blob/main/examples/RotatedSurfaceCodeAnalysis.ipynb}{\texttt{trmue/relay/examples}}.\\
            \hline

            BP-OSD-CS-10
            & \href{https://github.com/quantumgizmos/ldpc}{\texttt{quantumgizmos/ldpc}} 2.4.1
            & Parallel min-sum BP; maximum iterations: $10\,000$; scaling factor: $1.0$.
            Combination-sweep OSD of order $10$ upon BP nonconvergence. \\
            \hline

            Belief matching
            & \href{https://github.com/oscarhiggott/BeliefMatching}{\texttt{BeliefMatching}} 0.2.0;
            \texttt{ldpc} 2.4.1; \texttt{PyMatching} 2.4.0
            & Parallel sum-product BP; maximum iterations: $30$; matching post-processing upon BP nonconvergence. \\
            \hline

            MWPM
            & \href{https://github.com/oscarhiggott/PyMatching}{\texttt{PyMatching}} 2.4.0
            & Graphlike DEM decomposition; \texttt{enable\_correlations=False}. \\
            \hline

            Correlated matching
            & Ref.~\cite{he2025experimental}
            & --- \\
            \hline

            Tesseract
            & \href{https://github.com/quantumlib/tesseract-decoder}{\texttt{tesseract-decoder}}
            & \texttt{pqlimit}$=10^6$; \texttt{det\_beam}$=20$;
            \texttt{beam\_climbing=True}; \texttt{no\_revisit\_dets=True};
            $21$ detector orders. \\

        \end{tabular}
    \end{ruledtabular}
\end{table}

\twocolumngrid

\bibliography{ref}

\end{document}